\documentclass[aps,prd,10pt,reprint,twocolumn,superscriptaddress,preprintnumbers,nofootinbib,floatfix,longbibliography]{revtex4-1}

\usepackage[T1]{fontenc}
\usepackage[utf8]{inputenc}
\usepackage[english]{babel}
\usepackage{amsmath,amsthm,amssymb,amsfonts,mathrsfs,amsbsy,bm}
\usepackage{mathtools}
\usepackage{comment}
\usepackage{tensor}
\usepackage{slashed}
\usepackage{tikz}
\usepackage{esint}
\usepackage[a4paper,margin=1.3cm]{geometry}
\usepackage{cancel}
\usepackage{graphicx}
\usepackage{multirow}
\usepackage{booktabs}
\usepackage{xcolor}
\usepackage{placeins}
\colorlet{BLUE}{blue}
\usetikzlibrary{quotes,angles,arrows,decorations.markings,decorations.pathmorphing,arrows.meta,patterns}
\usepackage{hyperref}
\hypersetup{colorlinks=true,breaklinks=true,citecolor=black,linkcolor=black,urlcolor=black,pdftitle={Atomic and astrophysical signatures of a dimension-six CPT-even Lorentz-violating photon operator},pdfauthor={E. L. C. Cordeiro, M. A. Anacleto, A. A. Araujo Filho, F. A. Brito, J. M. O. Neto, E. Passos}}
\graphicspath{{figures/}}

\newcommand{\be}{\begin{equation}}
\newcommand{\ee}{\end{equation}}
\newcommand{\Be}{\begin{eqnarray}}
\newcommand{\Ee}{\end{eqnarray}}

\newcommand{\mincir}{\raise-3.truept\hbox{\rlap{\hbox{$\sim$}}\raise4.truept\hbox{$<$}\ }}
\newcommand{\magcir}{\raise-3.truept\hbox{\rlap{\hbox{$\sim$}}\raise4.truept\hbox{$>$}\ }}

\providecommand{\U}[1]{}

\newcommand{\ie}{\begin{equation}}
\newcommand{\fe}{\end{equation}}
\newcommand{\se}{\begin{eqnarray}}
\newcommand{\ff}{\end{eqnarray}}

\newif\ifshowchanges
\showchangestrue
\providecommand{\doi}[1]{\href{https://doi.org/#1}{\nolinkurl{#1}}}

\begin{document}
\emergencystretch=4em

\title{{Atomic and astrophysical signatures of a dimension-six CPT-even Lorentz-violating photon operator}}

\author{E. L. C. Cordeiro}
\email{erick.lucas@estudante.ufcg.edu.br}
\affiliation{Departamento de F\'isica, Universidade Federal de Campina Grande, Caixa Postal 10071, 58429--900 Campina Grande, Para\'iba, Brazil.}

\author{M. A. Anacleto}
\email{anacleto@df.ufcg.edu.br}
\affiliation{Departamento de F\'isica, Universidade Federal de Campina Grande, Caixa Postal 10071, 58429--900 Campina Grande, Para\'iba, Brazil.}
\affiliation{Unidade Acad\^emica de Matem\'atica, Universidade Federal de Campina Grande, Caixa Postal 10071, 58429--900 Campina Grande, Para\'iba, Brazil.}

\author{A. A. Ara\'{u}jo Filho}
\email{dilto@fisica.ufc.br}

\affiliation{Departamento de F\'isica, Universidade Federal da Para\'iba, Caixa Postal 5008, 58051--970, Jo\~ao Pessoa, Para\'iba, Brazil.}

\affiliation{Departamento de F\'isica, Universidade Federal de Campina Grande, Caixa Postal 10071, 58429--900 Campina Grande, Para\'iba, Brazil.}

\affiliation{Center for Theoretical Physics, Khazar University, 41 Mehseti Street, Baku, AZ-1096, Azerbaijan.}

\author{F. A. Brito}
\email{fabrito@df.ufcg.edu.br}
\affiliation{Departamento de F\'isica, Universidade Federal de Campina Grande, Caixa Postal 10071, 58429--900 Campina Grande, Para\'iba, Brazil.}
\affiliation{Unidade Acad\^emica de Matem\'atica, Universidade Federal de Campina Grande, Caixa Postal 10071, 58429--900 Campina Grande, Para\'iba, Brazil.}

\author{J. M. O. Neto}
\email{joel.ufcg.aluno@gmail.com}
\affiliation{Departamento de F\'isica, Universidade Federal de Campina Grande, Caixa Postal 10071, 58429--900 Campina Grande, Para\'iba, Brazil.}

\author{E. Passos}
\email{passos@df.ufcg.edu.br}
\affiliation{Departamento de F\'isica, Universidade Federal de Campina Grande, Caixa Postal 10071, 58429--900 Campina Grande, Para\'iba, Brazil.}
\affiliation{Unidade Acad\^emica de Matem\'atica, Universidade Federal de Campina Grande, Caixa Postal 10071, 58429--900 Campina Grande, Para\'iba, Brazil.}

\date{\today}

\begin{abstract}
We study a photon operator of dimension six that breaks Lorentz symmetry through a constant vector $u^\mu$ and preserves the combined symmetry of charge conjugation, parity and time reversal (CPT). The two photon polarizations obey the same dispersion relation. For generic oblique propagation, one electric polarization tilts out of the plane normal to the wave vector. To first order in the coupling $g$, the signed angle between the group velocity and the wave vector equals minus twice this tilt. {For $|\mathbf u|\ne0$, the potential of a point charge acquires a contact term and two angular terms of ranks two and four, both proportional to $1/r^3$ at separation $r$.} {The ratio $\tau=(u^0)^2/|\mathbf u|^2$ fixes their relative weights. The contact term vanishes at $\tau=3/5$ and the quadrupole changes sign at $\tau=6/7$. At fixed $|\mathbf u|$, the coefficient of rank four is independent of $\tau$.} These moments govern the variation of the scattering cross section with beam orientation. Two combinations of hydrogen hyperfine levels isolate them separately. In the timelike rest frame, static charges obey Coulomb's law exactly, while positronium probes $g$ through virtual annihilation. For $g>0$ and conventional electron dispersion, photon survival along two Galactic directions gives $g^{-1/2}\gtrsim1.2\times10^{14}~\mathrm{GeV}$ for every orientation of a lightlike vector normalized to $u^0=1$ in the Galactic observer frame.
{ For a common coupling and to leading order in the relative boost between frames, this limits the quadrupole amplitude in hydrogen $2P_{3/2}$ to about $2.9\times10^{-26}~\mathrm{Hz}$. We obtain the spherical dispersion coefficients through rank four. Including GRB~221009A strengthens the timing bounds obtained by minimizing over the orientation of the preferred axis.}
\end{abstract}
\maketitle
\tableofcontents
\section{Introduction}\label{sec:introduction}

Can a preferred direction change the speed of light while leaving Coulomb's law intact? A light pulse samples a pole of the photon propagator. Two charges at rest exchange a virtual photon at zero frequency and finite momentum, and their interaction also depends on how the photon couples to the current. Both limits are accessible within the Standard Model Extension, whose photon sector admits gauge invariant operators of arbitrary dimension~\cite{ColladayKostelecky1998,BaileyKostelecky2004,KosteleckyMewes2009}.

The dimension five operator of Myers and Pospelov gives opposite frequency shifts to the two photon helicities~\cite{MyersPospelov2003}. For the CPT even operator of dimension six studied in Refs.~\cite{Mattingly2008,Maccione2009}, the correction to the squared angular frequency is quartic in the wave number and identical for both polarizations in the timelike rest frame. Modified dispersion also alters the density of photon states, as we found in earlier studies of thermal radiation in electrodynamics with higher derivatives~\cite{AraujoMalufPodolsky2021,AraujoThermalReservoir2021,AraujoPetrovDispersion2021}. The arrival times of photons from gamma ray bursts constrain the energy dependence of the speed of light~\cite{Vasileiou2013,LHAASO2024}, while the survival of Galactic photons at petaelectronvolt energies constrains the threshold for decay into an electron and a positron~\cite{LHAASO2021,LHAASO2022}. Combining sources across the sky also tests whether the dispersion depends on direction~\cite{Kislat2015,Guerrero2025}.

The field of a point charge offers a complementary test. In bumblebee gravity with independent metric and connection, a spacelike vector produces a quadrupole in the leading $1/r$ potential between charges a distance $r$ apart, affecting both electron scattering and hydrogen levels~\cite{araujo2026non}. In a CPT odd photon theory, Borges and Ferrari obtained a $1/r^3$ quadrupole at second order in a dimension five interaction~\cite{BorgesFerrari2022}. The angular dependence of photon exchange enters the differential cross section for fermion scattering~\cite{DosSantosFerreira2018} and the energy shifts of hydrogen~\cite{YoderAdkins2012}. A quadrupole can also arise in the atom itself when the perturbed ground state loses spherical symmetry~\cite{BorgesBarone2016Hydrogen,Soares2026Hydrogen}.

 We study the dimension six photon operator in flat spacetime with conventional matter and a minimally coupled current. {For $|\mathbf u|\ne0$, the potential of a point charge contains a term of rank four proportional to $1/r^3$ at first order in $g$.} An ordinary electric multipole of this rank falls as $1/r^5$ outside a localized source~\cite{Jackson1998}. {At fixed coupling and $|\mathbf u|$, the coefficient of rank four is constant, while the quadrupole changes sign within the spacelike range at $\tau=(u^0)^2/|\mathbf u|^2=6/7$.} {Rotating the scattering beam probes both angular terms. In hydrogen, combinations of magnetic sublevels isolate the quadrupole in $P$ states and the moment of rank four in $D$ states. Their signed amplitude ratio determines $\tau$ in the laboratory independently of $g$.} In the timelike rest frame, Coulomb's law remains exact even though light is dispersive. Positronium can still probe the modification because the virtual photon in triplet annihilation carries nonzero energy.

\section{Field equations and photon polarizations}\label{sec:theoretical}

We use natural units ($\hbar=c=1$) and the Minkowski metric $\eta_{\mu\nu}=\mathrm{diag}(1,-1,-1,-1)$. Greek indices run over the spacetime coordinates $x^\mu=(t,\mathbf x)$ and Latin indices on field tensors run over the spatial coordinates. A hat denotes a spatial unit vector. The sign of $u^2=(u^0)^2-|\mathbf u|^2$ distinguishes the timelike ($u^2>0$), spacelike ($u^2<0$) and lightlike ($u^2=0$) backgrounds. The electromagnetic potential $A_\mu$ has field strength $F_{\mu\nu}=\partial_\mu A_\nu-\partial_\nu A_\mu$. For the constant dimensionless background $u^\mu=(u^0,\mathbf u)$, define $B^\nu=u_\alpha F^{\alpha\nu}$ and the directional derivative $\partial_u=u^\mu\partial_\mu$. The Lagrangian density for the photon coupled to a conserved electromagnetic current $j^\mu$ is
\begin{equation}
 \mathcal L=-\frac14 F_{\mu\nu}F^{\mu\nu}
 -\frac g2 B_\nu\partial_u^2 B^\nu-j_\mu A^\mu,
 \qquad g=\frac{\beta_\gamma^{(6)}}{M_{\rm Pl}^2},
 \label{eq:lagrangian}
\end{equation}
where $M_{\rm Pl}$ is the Planck mass and $\beta_\gamma^{(6)}$ is the dimensionless coefficient of the photon operator. The coupling $g$ has mass dimension $-2$. We work at tree level with a conventional renormalized matter sector and a single photon coefficient. Radiative corrections can generate further operators in the interacting theory~\cite{Collins2004}. The second term is the CPT even photon operator given in Refs.~\cite{Mattingly2008,Maccione2009,Liberati2013}. The four factors of $u^\mu$ imply that the simultaneous replacements $u^\mu\to a u^\mu$ and $g\to g/a^4$ leave the theory invariant for any real constant $a\ne0$.

We use the effective field theory (EFT) at energies and momenta $P$ satisfying $|g|(|u^0|+|\mathbf u|)^4P^2\ll1$. For a fixed normalization of $u^\mu$, the coupling defines the scale $M_*=|g|^{-1/2}$. The additional poles of the unexpanded action in the unit timelike and lightlike frames lie outside this range.

The induced terms of dimension four include
\begin{align}
 \delta\mathcal L^{(4)}={}&-\frac14(k_F)_{\mu\nu\rho\sigma}
 F^{\mu\nu}F^{\rho\sigma} +\frac{i}{2}c_{\mu\nu}\bar\psi\gamma^\mu
 \overleftrightarrow{D}^{\,\nu}\psi ,
\end{align}
where $(k_F)_{\mu\nu\rho\sigma}$ and $c_{\mu\nu}$ are dimensionless. In the fermion self energy, power counting permits a contribution to $c_{\mu\nu}$ of order $e^2g\Lambda^2/(16\pi^2)$ times tensors built from $u^\mu$, where $e$ is the electromagnetic coupling and $\Lambda$ is the cutoff. We assume that matching or symmetry suppresses the lower dimensional terms at the scales considered~\cite{Collins2004}.

Varying Eq.~\eqref{eq:lagrangian} and using the Bianchi identity gives Maxwell's equations in terms of the electromagnetic excitation tensor $\mathcal H^{\mu\nu}$,
\Be
 &&\partial_\mu\mathcal H^{\mu\nu}=j^\nu, \qquad
 \partial_{[\alpha}F_{\mu\nu]}=0,\nonumber\\&&
 \mathcal H^{\mu\nu}=F^{\mu\nu}
 +g\partial_u^2(u^\mu B^\nu-u^\nu B^\mu).
\Ee
The brackets on the indices denote antisymmetrization. Antisymmetry of $\mathcal H^{\mu\nu}$ gives $\partial_\nu j^\nu=0$. In the rest frame of a timelike background, $u^\mu=(U,\mathbf 0)$ with $U=u^0>0$, the electric components satisfy $\mathcal H^{0i}=(1+gU^4\partial_t^2)F^{0i}$, while $\mathcal H^{ij}=F^{ij}$. It is important to mention that an oscillating electric field probes the operator even in an isotropic vacuum, whereas the electrostatic field in this frame obeys the ordinary Gauss law.

For a Fourier mode $\mathrm e^{-ik\cdot x}$, $k^\mu=(\omega,\mathbf k)$ is the wave four vector, $\omega$ the angular frequency and $p=|\mathbf k|$ the wave number. The background projection is $s=u\cdot k=\eta_{\mu\nu}u^\mu k^\nu$. The kinetic operator $K^{\mu\nu}$ in the Fourier field equation $K^{\mu\nu}A_\nu=j^\mu$ has the Maxwell form with a momentum dependent tensor $m^{\mu\nu}$,
\begin{align}
 m^{\mu\nu}&=\eta^{\mu\nu}-g s^2u^\mu u^\nu,
 & Q^\mu&=m^{\mu\nu}k_\nu,\nonumber\\
 D&=k\cdot Q=k^2-g s^4,
 & K^{\mu\nu}&=-D m^{\mu\nu}+Q^\mu Q^\nu.
\end{align}
Here, $K^{\mu\nu}k_\nu=0$. Its cofactor matrix is $H D^2 k_\mu k_\nu$, with $H=-\det(m^{\mu\nu})=1-gu^2s^2$. The squared factor is the metric form of the nonbirefringent dispersion polynomial derived by Kosteleck\'y and Mewes~\cite{KosteleckyMewes2009}. The momentum dependence of $m^{\mu\nu}$ also permits $H=0$. Its contribution to charge exchange follows from the conserved current amplitude in Sec.~\ref{sec:propagator}. At generic momentum both polarizations orthogonal to $k^\mu$ and $u^\mu$ have eigenvalue $-D$. Their common dispersion relation is
\begin{equation}
 D(\omega,\mathbf k)=\omega^2-p^2
      -g(u^0\omega-\mathbf u\cdot\mathbf k)^4=0.
 \label{eq:disp}
\end{equation}
On this surface, $Q\cdot A=0$ for $Q^\mu\ne0$. Since $Q\cdot k=0$, the plane wave field strength obeys $Q^\mu F_{\mu\nu}=0$. Its time component fixes the polarization of the electric field $\mathbf E$, with components $E^i=F^{i0}$,
\begin{equation}
 (\mathbf k-gs^3\mathbf u)\cdot\mathbf E=0.
 \label{eq:electricplane}
\end{equation}
For an oblique wave, one linear polarization points along $\mathbf k\times\mathbf u$. The other lies in the plane of $\mathbf k$ and $\mathbf u$ and can have an electric component along $\mathbf k$. The condition $Q\cdot A=0$ leaves three potential components, and the gauge shift $A^\mu\to A^\mu+\lambda k^\mu$, with arbitrary amplitude $\lambda$, leaves two physical amplitudes. The longitudinal electric projection belongs to one of those two modes. In a uniaxial crystal, the electric field of the extraordinary wave can likewise tilt away from the plane normal to the wave vector, while Gauss's law keeps the displacement field in that plane~\cite{BornWolf1999}. In the present theory both polarizations share each frequency root. The cubic correction of Myers and Pospelov, by comparison, changes sign between circular polarizations~\cite{MyersPospelov2003}. For $s=0$, Eq.~\eqref{eq:electricplane} gives the ordinary transverse Maxwell field.

\section{Propagation in the three backgrounds}\label{sec:dispersion}

Let $\omega_\gamma$ denote the positive photon frequency that approaches $p$ as $g\to0$. For propagation along the unit wave normal $\mathbf n=\mathbf k/p$, define $a=u^0-\mathbf u\cdot\mathbf n$. Substitution of the Maxwell frequency into the term proportional to $g$ gives
\begin{equation}
 \omega_\gamma=p+\tfrac12 gp^3 a^4+O(g^2p^5).
 \label{eq:photonEFT}
\end{equation}
We expand at small momentum with $u^\mu$ and $\mathbf n$ fixed. The group velocity is normal to the surface of constant frequency. In an anisotropic vacuum this normal can tilt away from $\mathbf k$. Implicit differentiation of Eq.~\eqref{eq:disp} gives the exact group velocity $\mathbf v_g=\nabla_{\mathbf k}\omega$ at a simple root,
\begin{equation}
 \mathbf v_g=\frac{\mathbf k-2g s^3\mathbf u}{\omega-2g s^3u^0}.
 \label{eq:groupExact}
\end{equation}
Writing $\mathbf u_\perp=\mathbf u-(\mathbf u\cdot\mathbf n)\mathbf n$, the projection along the wave normal and the transverse component on the photon solution are
\begin{align}
 \mathbf n\cdot\mathbf v_g
  &=1+\tfrac32 gp^2a^4+O(g^2p^4),\nonumber\\
 \mathbf v_{g\perp}&=-2gp^2a^3\mathbf u_\perp+O(g^2p^4).
 \label{eq:groupEFT}
\end{align}
At leading order the radial group speed shift of a wave packet is three times the phase speed shift. In particular, $(\mathbf n\cdot\mathbf v_g-v_{\rm ph})/v_{\rm ph}=gp^2a^4+O(g^2p^4)$, where $v_{\rm ph}=\omega_\gamma/p$ is the phase speed.

The tilt of the electric polarization fixes the direction of the ray for an oblique wave. Let $U_\perp=|\mathbf u_\perp|>0$ and $u_\parallel=\mathbf u\cdot\mathbf n$. The unit vector $\mathbf e=\mathbf u_\perp/U_\perp$ points towards the transverse projection of the background. For the linear polarization in the $(\mathbf n,\mathbf e)$ plane, define the signed ratio $r_E=(\mathbf E\cdot\mathbf n)/(\mathbf E\cdot\mathbf e)$. The angle $\delta_g$ of the ray is measured from $\mathbf n$ towards $\mathbf e$. Equations~\eqref{eq:electricplane} and~\eqref{eq:groupExact} give, when the indicated ratios are finite,
\begin{align}
 r_E&=\frac{gs^3 U_\perp}{p-gs^3u_\parallel},\nonumber\\
 \tan\delta_g&=\frac{\mathbf v_g\cdot\mathbf e}{\mathbf v_g\cdot\mathbf n}
 =-\frac{2r_E}{1-(u_\parallel/U_\perp)r_E}.
\end{align}
At low momentum $r_E=gp^2a^3 U_\perp+O(g^2p^4)$ and $\delta_g=-2r_E+O(g^2p^4)$. Both polarizations share this ray deflection. The wave polarized along $\mathbf k\times\mathbf u$ remains transverse, while the other acquires the longitudinal projection $r_E$. The tilts vanish for a purely timelike background, for propagation along the spatial axis, and for each protected direction with $s=0$.

\subsection{Timelike background}\label{sec:timelike}

\begin{figure}[!htbp]
\centering
\includegraphics[width=\columnwidth]{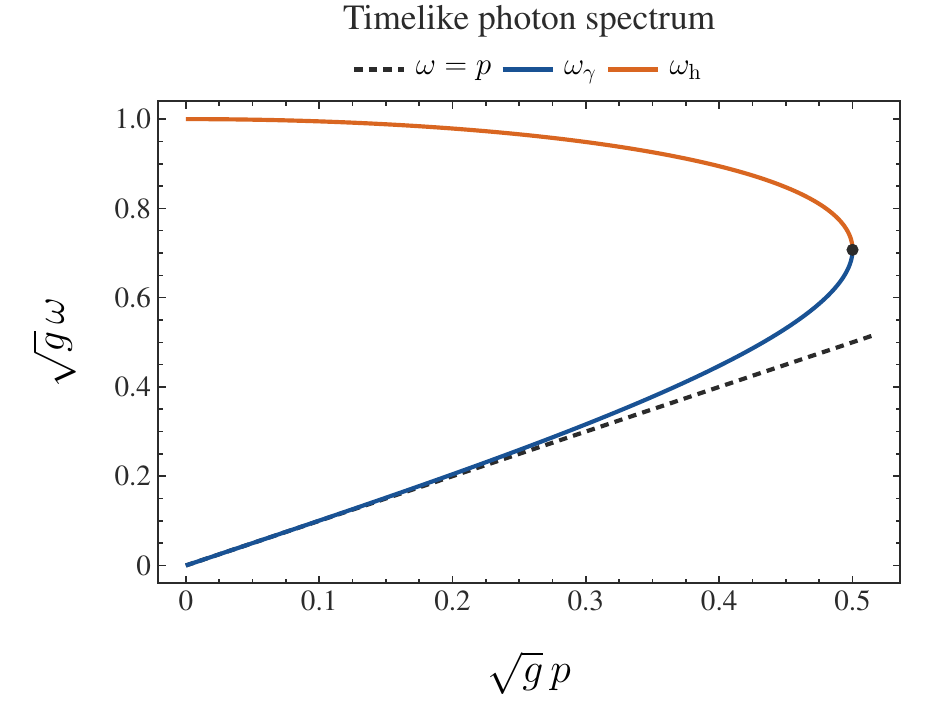}
\caption{Positive transverse frequencies in the timelike rest frame for $g>0$ and $U=1$. The axes give the dimensionless wave number $\sqrt{g}\,p$ and frequency $\sqrt{g}\,\omega$. The lower curve approaches the Maxwell line $\omega=p$ at small momentum. The dot marks its meeting with the upper root at $\sqrt{g}\,p=1/2$.}
\label{fig:timelike}
\end{figure}

Take $u^\mu=(U,\mathbf 0)$, with $U>0$, and write $b=gU^4$. The transverse equation $\omega^2-p^2-b\omega^4=0$ yields
\begin{align}
 \omega_{\gamma}^2&=\frac{2p^2}{1+\sqrt{1-4bp^2}},\\
 \omega_{\rm h}^2&=\frac{1+\sqrt{1-4bp^2}}{2b},
\end{align}
where the subscript $\mathrm h$ denotes the heavy mode. Each squared frequency admits both signs of $\omega$. At low momentum, $\omega_\gamma^2=p^2+bp^4+O(b^2p^6)$, which recovers the isotropic dimension six dispersion of Ref.~\cite{Mattingly2008}. In the unexpanded dimension six action with $b>0$, the second positive frequency starts at $1/\sqrt b$. The two frequencies meet at $p=1/(2\sqrt b)$ and $\omega=1/\sqrt{2b}$, as shown in Fig.~\ref{fig:timelike}. Along either curve the slope is $p/[\omega(1-2b\omega^2)]$. The slopes have opposite signs and diverge as the two roots approach one another. Above the merger all four frequencies are complex. For $b<0$, $\omega_\gamma^2$ is positive for $p>0$ and $\omega_{\rm h}^2$ is negative. 

The timelike model of Schreck~\cite{Schreck2014photon} illustrates how two actions agree at low momentum. Its transverse polynomial is $D_{\rm S}=\omega^2-p^2-\kappa\omega^2(\omega^2+p^2)$, with $\kappa=\kappa_{\rm tr-}^{00}$ the isotropic coefficient of mass dimension $-2$ in that model. Setting $\kappa=b/2$ gives $D-D_{\rm S}=-(b/2)\omega^2(\omega^2-p^2)$. The two theories give the same first order photon shift because this difference vanishes on the Maxwell cone. For $b>0$ their formal heavy gaps at $p=0$ are $1/\sqrt b$ for the present action and $\sqrt{2/b}$ in Ref.~\cite{Schreck2014photon}.

\subsection{Spacelike background}\label{sec:spacelike}

\begin{figure}[!htbp]
\centering
\includegraphics[width=\columnwidth]{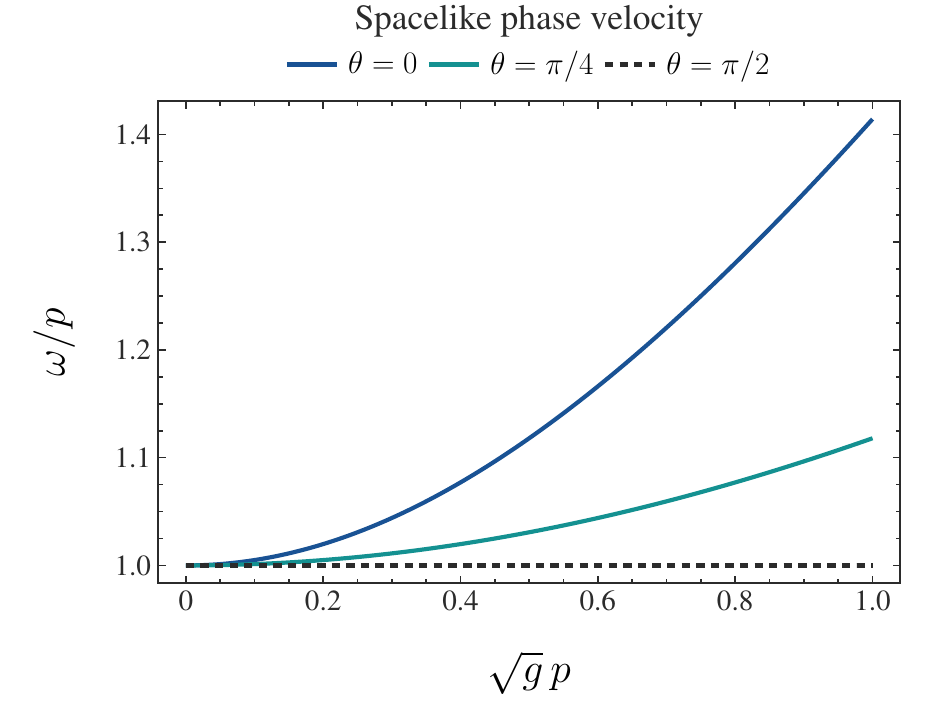}
\caption{Phase speed $\omega/p$ as a function of $\sqrt{g}\,p$ for the positive frequency photon in a spacelike background with $U=1$ and $g>0$. The angle $\theta$ is measured from the preferred axis. The perpendicular wave remains on the Maxwell cone at every momentum.}
\label{fig:spacelike}
\end{figure}

Choose the unit vector $\hat{\mathbf z}$ along the spacelike background and write $u^\mu=(0,U\hat{\mathbf z})$, with $U=|\mathbf u|$. The angle $\theta$ between the wave vector and this axis fixes $c_\theta=\cos\theta=\mathbf n\cdot\hat{\mathbf z}$ and $k_z=p c_\theta$. The derivatives along $u$ are purely spatial. The wave equation remains quadratic in frequency, with a single pair of roots satisfying $\omega^2=p^2+b k_z^4=p^2(1+bp^2 c_\theta^4)$. At $c_\theta=0$ the Maxwell cone is exact. Along the preferred axis the result reduces to the axial dispersion obtained for the projected scalar theory in Ref.~\cite{deFarias2024}. In three spatial dimensions, the factor $c_\theta^4$ determines how rapidly this effect falls away from the axis. For instance, at $45^\circ$ the shift in $\omega^2$ is one quarter of its axial value at the same $p$. Figure~\ref{fig:spacelike} illustrates the angular dependence. Reversing $\mathbf k$ leaves the frequency unchanged.

The positive root has group velocity $(\mathbf k+2b k_z^3\hat{\mathbf z})/\omega$. For $b>0$ the frequency is real for all momenta in the truncated polynomial. For $b<0$ and $c_\theta\ne0$ the radial slope vanishes at $p=1/(\sqrt{2|b|}\,c_\theta^2)$, while the frequency vanishes at the larger momentum $p=1/(\sqrt{|b|}\,c_\theta^2)$. Beyond it the roots are imaginary. The first momentum  marks the maximum of the positive frequency. {These imaginary frequencies occur beyond the range of the momentum expansion.}

\subsection{Lightlike background}\label{sec:lightlike}

For the lightlike background $u^\mu=U(1,\hat{\mathbf z})$, $U=u^0=|\mathbf u|$ fixes its normalization in the chosen observer frame. The frequency satisfies $D=\omega^2-p^2-b(\omega-pc_\theta)^4=0$. The low momentum shift is $bp^3(1-c_\theta)^4/2$. It vanishes exactly along $+\hat{\mathbf z}$ and reaches $8bp^3$ along $-\hat{\mathbf z}$ at first order. At right angles one recovers the complete timelike polynomial. The distinction between the two axial directions follows from the time component of $u^\mu$. For a fixed $\mathbf k$, the negative frequency partner is $-\omega_\gamma(-\mathbf k)$. For $b>0$ and $p\sqrt b\ll1$, the other two roots are $\omega_{\rm h}^{(\pm)}=\pm b^{-1/2}+2pc_\theta+O(\sqrt b\,p^2)$. Reversing the wave vector reverses the displacement of both heavy frequencies.

\begin{figure}[!htbp]
\centering
\includegraphics[width=\columnwidth]{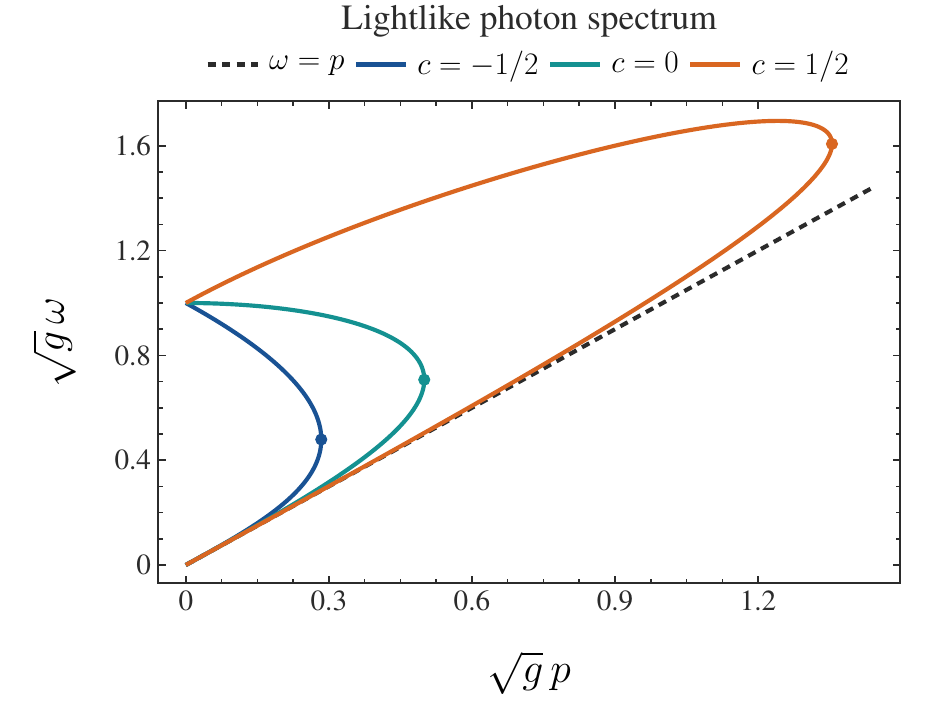}
\caption{Scaled transverse frequencies $\sqrt{g}\,\omega$ versus $\sqrt{g}\,p$ for the lightlike vector $u=(1,\hat{\mathbf z})$ and $g>0$. The two roots meet at the marked point for each incidence angle, with $c=\cos\theta$. The Maxwell relation $\omega=p$ is shown for comparison.}
\label{fig:null}
\end{figure}

\begin{figure}[!htbp]
\centering
\includegraphics[width=\columnwidth]{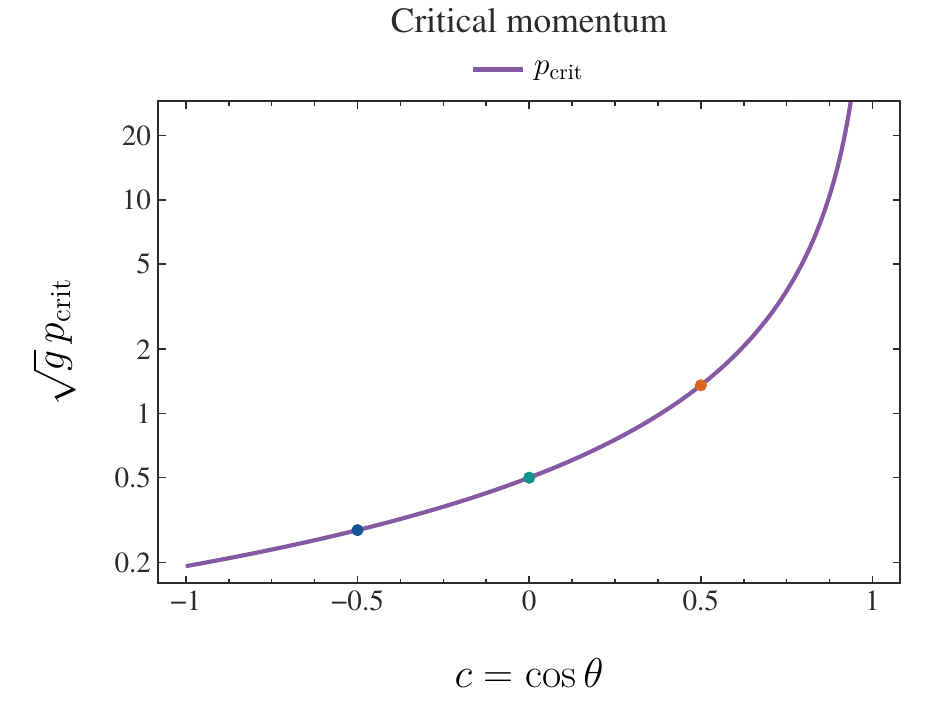}
\caption{Critical wave number $p_{\rm crit}$ at which the two positive frequencies coincide, in the dimensionless units $x_*=\sqrt{g}\,p_{\rm crit}$. The horizontal axis gives $c=\cos\theta$ for the lightlike background with $u^0=1$ and $g>0$. The boundary starts at $1/(3\sqrt{3})$ for antiparallel propagation, passes through $1/2$ at right angles, and diverges as $c\to1$.}
\label{fig:null-critical}
\end{figure}

The angular dependence of the real roots can also be found in closed form. For $b>0$ define the dimensionless wave number $x=p\sqrt b$ and the phase speed $v=\omega/p$. Every positive real root satisfies $v\ge1$. For $-1\le c_\theta<1$, the dispersion relation gives $x=\sqrt{v^2-1}/(v-c_\theta)^2$. This wave number vanishes at $v=1$ and as $v\to\infty$. Its unique maximum occurs at $v^2+c_\theta v-2=0$. Let $p_{\rm crit}$ be the wave number where the two positive frequencies meet. Their common phase speed $v_*$ and scaled wave number $x_*=\sqrt b\,p_{\rm crit}$ are
\begin{equation}
 v_* =\frac{\sqrt{c_\theta^2+8}-c_\theta}{2},\qquad
 x_* =\frac{\sqrt{v_*^2-1}}{(v_*-c_\theta)^2}.
\end{equation}
Figure~\ref{fig:null} shows the two positive roots below $x_*$. They merge at the critical momentum shown in Fig.~\ref{fig:null-critical} and become complex above it. Their boundary lies at $x_*=1/(3\sqrt3)$ for antiparallel propagation and $x_*=1/2$ for perpendicular propagation. It recedes to infinity as $c_\theta\to1$. For $c_\theta=1$ the quartic contains an exact factor $\omega-p$ and the two positive roots remain distinct at every finite $p>0$. The negative roots follow by reversing both $\omega$ and $c_\theta$. 

For $b<0$, the function $D(\omega)$ is strictly convex since $\partial_\omega^2 D=2+12|b|(\omega-pc_\theta)^2$. Its value at $\omega=pc_\theta$ is $-p^2(1-c_\theta^2)$ and it tends to $+\infty$ at both frequency extremes. For $p>0$ there are exactly two real roots, including the axial cases where $\omega=pc_\theta$ is a simple root. The other two form a complex conjugate pair. For either sign of $b$, the solutions continuous at $g=0$ are selected by Eq.~\eqref{eq:photonEFT} within the effective theory.
\section{Photon exchange between conserved currents}\label{sec:propagator}

{We retain $u^\mu$ in the general exchange amplitude and set $U=1$ in the three representative frames. For a lightlike vector this choice fixes $u^0=1$ in the specified frame.} A conserved source distinguishes a physical pole from a singularity introduced by the gauge choice. We add the covariant gauge fixing term $-(\partial\cdot A)^2/(2\xi)$, with gauge parameter $\xi$, and write $iG_{\mu\nu}$ for the photon propagator. For $k^2\ne0$, $T_{\mu\nu}=\eta_{\mu\nu}-k_\mu k_\nu/k^2$ projects orthogonally to $k^\mu$, and $v_\mu=T_{\mu\nu}u^\nu=u_\mu-sk_\mu/k^2$ is the corresponding projection of the background. On the subspace orthogonal to $k$, the quadratic operator reads $-D T_{\mu\nu}+g s^2 k^2 v_\mu v_\nu$. Its eigenvalue along $v$ is $-k^2H$, where $H=1-gu^2s^2$. Inverting the operator gives
\begin{equation}
 G_{\mu\nu}=-\frac{1}{D}
 \left(T_{\mu\nu}+\frac{g s^2}{H}v_\mu v_\nu\right)
 -\xi\frac{k_\mu k_\nu}{(k^2)^2}.
\end{equation}
Let $J^\mu$ denote the Fourier amplitude of the conserved current, so that $k\cdot J=0$. The exchange amplitude, with its overall factor $i$ suppressed, reduces to
\begin{equation}
 \mathcal A_J=J^{*\mu}G_{\mu\nu}J^\nu
 =-\frac{1}{D}\left[J^*\!\cdot J+
 \frac{g s^2}{H}|u\cdot J|^2\right],
 \label{eq:saturated}
\end{equation}
where the asterisk denotes complex conjugation. Equation~\eqref{eq:saturated} extends directly to $k^2=0$ wherever its denominators are finite. In Maxwell theory it gives $-J^*\!\cdot J/k^2$.

Casana et al. studied dimension six terms quadratic in $\partial_\mu F^{\mu\nu}$ and coupled to a symmetric background tensor~\cite{CasanaEtAl2018}. A transverse Maxwell wave obeys $\partial_\mu F^{\mu\nu}=0$, so their field equation admits the ordinary photon cone. The term $gs^4$ in Eq.~\eqref{eq:disp} shifts the cone for $g\ne0$ and $s\ne0$.

The interaction between charges probes both the photon propagator and its coupling to the current. A perturbative redefinition of the photon field transforms the source term $j_\mu A^\mu$ along with the kinetic term and preserves the exchange amplitude~\cite{CriadoPerezVictoria2019}. For the minimal coupling in Eq.~\eqref{eq:lagrangian}, static charges select $G_{00}$. Virtual annihilation in positronium selects the spatial components at nonzero energy.

At frequencies and momenta well below the scale $M_*=|g|^{-1/2}$ set by the coupling, the two poles continuous at $g=0$ give the Maxwell photon polarizations with the dispersion in Eq.~\eqref{eq:photonEFT}. The quadratic action treated exactly also has poles at frequencies of order $M_*$ in the normalized timelike and lightlike frames. In particular, a timelike background with $g>0$ has a longitudinal electric oscillator of negative energy at $\omega=1/\sqrt{g}$. Appendix~\ref{app:poles} gives the current residues and the separate treatment of coincident poles. We use the low energy expansion for the leading atomic shifts and scattering corrections~\cite{Simon1990}. 
\section{Static interaction}\label{sec:potentials}

Consider two charges $e_1$ and $e_2$ at rest, with separation vector $\mathbf r$ of length $r$. Writing their interaction energy as $E_{\rm int}=e_1e_2 V(\mathbf r)$, we obtain
\begin{equation}
 V(\mathbf r)=\int\frac{\mathrm d^3q}{(2\pi)^3}
                 \,e^{i\mathbf q\cdot\mathbf r}G(\mathbf q),
 \label{eq:static-ft}
\end{equation}
where $\mathbf q$ is the momentum transfer and $G(\mathbf q)=G_{00}(0,\mathbf q)$ is the static exchange kernel. Equation~\eqref{eq:saturated} gives
\begin{equation}
 \begin{gathered}
 G(\mathbf q)=\frac{1+g|\mathbf u|^2 q_u^2}
 {(q^2+g q_u^4)(1-g u^2 q_u^2)},\\
 q_u=\mathbf u\cdot\mathbf q,\qquad q=|\mathbf q|.
 \end{gathered}
\end{equation}
This projection includes the mixing of the scalar and vector potentials when both $u^0$ and $\mathbf u$ are nonzero. Such mixing already occurs in Lorentz violating electrostatics at dimension four~\cite{BaileyKostelecky2004}.

In the timelike rest frame, $q_u=0$ and the interaction is exactly $V_{\rm C}=1/(4\pi r)$. The same static limit occurs in the timelike Myers--Pospelov model~\cite{ScatenaTurcati2014}. For the spacelike and lightlike backgrounds set $|\mathbf u|=1$ and choose the $z$ axis along $\mathbf u$, so $q_u=q_z$. The labels $\mathrm{t}$, $\mathrm{s}$ and $\mathrm{null}$ denote the timelike, spacelike and lightlike cases, respectively. The latter two kernels are
\begin{align}
 G_{\rm s}(\mathbf q)&=\frac{1}{q^2+gq_z^4},&
 G_{\mathrm{null}}(\mathbf q)&=(1+gq_z^2)G_{\rm s}(\mathbf q).
 \label{eq:static-kernels}
\end{align}
Both reduce to the Coulomb kernel for transverse momentum transfer. For parallel transfer the lightlike numerator also cancels the correction in the denominator.

\begin{figure}[!htbp]
\centering
\includegraphics[width=\columnwidth]{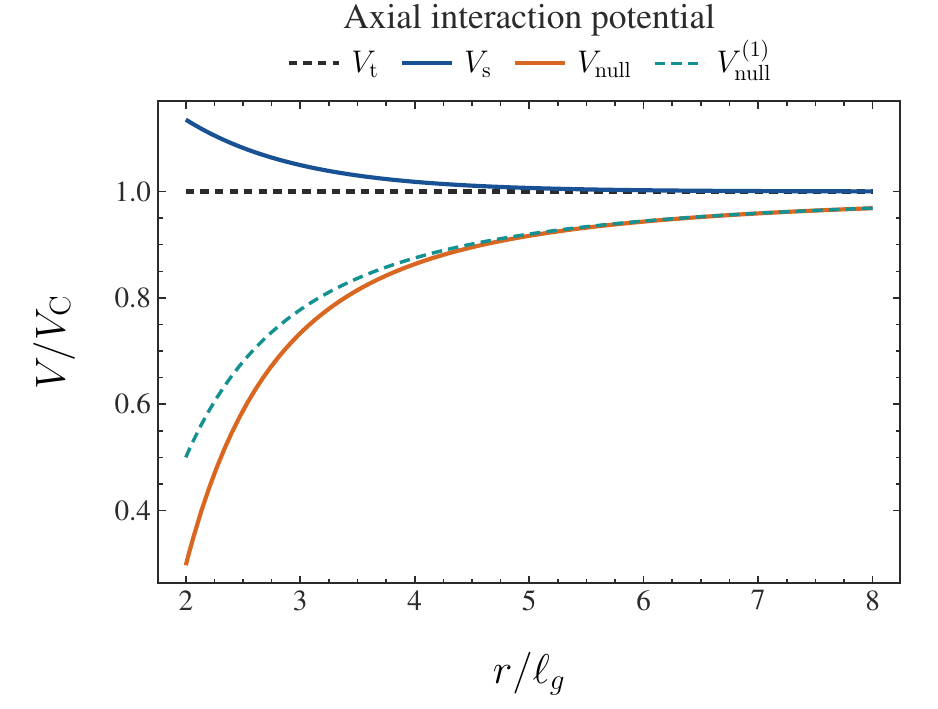}
\caption{Static potential along the preferred axis in units of the Coulomb potential $V_{\rm C}=1/(4\pi r)$, with $\ell_g=\sqrt{g}$ for $g>0$. The solid curves show the spacelike and lightlike potentials $V_{\rm s}$ and $V_{\mathrm{null}}$ of Eq.~\eqref{eq:exact-axis}. The horizontal dashed line gives the timelike result $V_{\rm t}=V_{\rm C}$. The other dashed curve shows the first order approximation $V_{\mathrm{null}}^{(1)}/V_{\rm C}=1-2\ell_g^2/r^2$, which approaches the full lightlike result at large $r/\ell_g$.}
\label{fig:axial-potential}
\end{figure}

For $g>0$ the spacelike and lightlike potentials follow from the same Fourier integral in the quadratic theory. Write $z=\mathbf r\cdot\hat{\mathbf u}$ for the axial separation and $\rho=|\mathbf r-z\hat{\mathbf u}|$ for its transverse distance. For $\rho>0$, integration over the transverse momentum $\mathbf q_\perp$ gives
\begin{align}
 V_{\rm s}(\rho,z)&=\frac{1}{2\pi^2}\int_0^\infty\!\mathrm d t\,\cos(tz)
 K_0\!\left(\rho t\sqrt{1+gt^2}\right),\\
 V_{\mathrm{null}}(\rho,z)&=(1-g\partial_z^2)V_{\rm s}(\rho,z),
\end{align}
where $t=|q_z|$ and $K_0$ is the order zero modified Bessel function of the second kind. The potential on the axis has a simple closed form. To take $\rho=0$, set $A_t=t^2(1+gt^2)$, choose an arbitrary subtraction scale $\mu_0>0$, and subtract $(q_\perp^2+\mu_0^2)^{-1}$ from $(q_\perp^2+A_t)^{-1}$ before integrating over $\mathbf q_\perp$, with $q_\perp=|\mathbf q_\perp|$. The finite result is $\ln(\mu_0^2/A_t)/(4\pi)$. Changing $\mu_0$ adds a multiple of $\delta(z)$ to the spacelike transform and of $(1-g\partial_z^2)\delta(z)$ to the lightlike one. For $z\ne0$ and any inverse length $m>0$, the one dimensional transform of $\ln(t^2+m^2)$ is $-e^{-m|z|}/|z|$. Defining the length $\ell_g=\sqrt{g}$ and setting $r=|z|$, we find
\begin{align}
 4\pi r V_{\rm s}(0,z)&=1+e^{-r/\ell_g},\notag\\
 4\pi r V_{\mathrm{null}}(0,z)&=1-\frac{2\ell_g^2}{r^2}
 -2\left(\frac{\ell_g}{r}+\frac{\ell_g^2}{r^2}\right)e^{-r/\ell_g}.
 \label{eq:exact-axis}
\end{align}
For charges separated along the preferred axis, the spacelike potential approaches the Coulomb value exponentially from above. The exponential probes momenta of order $\ell_g^{-1}$ and, at fixed $r>0$, decreases faster than any power of $g$ as $g\to0^+$. In the higher derivative model of Ref.~\cite{BorgesFerrariBarone2016}, a purely timelike background gives $(1-e^{-r/|d^0|})/(4\pi r)$, where $d^0$ is the temporal component of that model's background vector. Its magnitude sets the length over which the potential approaches the Coulomb value from below. Our lightlike background gives an axial $1/r^3$ tail already at first order in $g$, as shown in Fig.~\ref{fig:axial-potential}. The Fourier transform in Eq.~\eqref{eq:static-ft} samples all transfer directions for this separation, including the oblique transfers that produce the tail.

{For $U=|\mathbf u|\ne0$, write $\mathbf u=U\hat{\mathbf b}$ and define $\tau=(u^0)^2/U^2$, $g_{\rm st}=gU^4$ and $\mu=\hat{\mathbf b}\cdot\hat{\mathbf q}=\cos\theta_q$. Since $u^2=U^2(\tau-1)$, the vector is spacelike for $\tau<1$, lightlike for $\tau=1$ and timelike for $\tau>1$. At $U=0$ the kernel is exactly Coulombic. For either sign of $g$, expansion at $|g|(|u^0|+U)^4q^2\ll1$ gives}
\begin{equation}
 \begin{aligned}
 G_\tau&=\frac{1}{q^2}+{g_{\rm st}} F_\tau(\mu)+O(g^2q^2),\\
 F_\tau(\mu)&=\tau\mu^2-\mu^4.
 \end{aligned}
 \label{eq:static-kernel-eft}
\end{equation}

The Legendre expansion is
\begin{equation}
 F_\tau(\mu)=\left(\frac{\tau}{3}-\frac15\right)
 +\left(\frac{2\tau}{3}-\frac47\right)P_2(\mu)
 -\frac8{35}P_4(\mu).
\end{equation}

The angular average of $F_\tau$ is $h_\tau=\tau/3-1/5$. This constant gives a three dimensional contact term. Let $P_j$ denote the Legendre polynomial of degree $j$. The $P_2$ and $P_4$ components of $F_\tau$ transform, respectively, to $-3P_2/(4\pi r^3)$ and $15P_4/(8\pi r^3)$, with the angular functions evaluated at $c=\hat{\mathbf u}\cdot\hat{\mathbf r}=\cos\theta_r$, where $\theta_r$ is the angle between the separation vector and the preferred axis. Equivalently, the transforms of $q_z^2/q^2$ and $q_z^4/q^4$ follow by differentiating $1/(4\pi r)$ and $-r/(8\pi)$, including the contributions at the origin. To first order,
\begin{equation}
 V_\tau=V_{\rm C}+{g_{\rm st}} h_\tau\,\delta^3(\mathbf r)
 +\frac{{g_{\rm st}}}{4\pi}\,\operatorname{pv}\frac{H_\tau(c)}{r^3}+O(g^2),
 \label{eq:contact-multipoles}
\end{equation}
where $\delta^3(\mathbf r)$ is the three dimensional Dirac delta distribution and $\operatorname{pv}$ denotes the principal value with a spherical exclusion about $r=0$. {For separated charges, the angular factor is}

\begin{align}
 H_\tau(c)&=H_2(\tau)P_2(c)+H_4P_4(c),\nonumber\\
 H_2(\tau)&=\frac{12}{7}-2\tau,\qquad H_4=-\frac{12}{7}.
\end{align}
For $U=1$, the purely spatial and lightlike cases give

\begin{subequations}\label{eq:angular-profiles}
\begin{align}
 H_{\rm s}(c)
 &=\frac{12}{7}\bigl[P_2(c)-P_4(c)\bigr]\notag\\
 &=\frac{3}{2}(1-c^2)(5c^2-1),\label{eq:angular-spacelike}\\[2pt]
 H_{\mathrm{null}}(c)
 &=-\frac{2}{7}\bigl[P_2(c)+6P_4(c)\bigr]\notag\\
 &=-\frac{1}{2}(15c^4-12c^2+1).\label{eq:angular-lightlike}
\end{align}
\end{subequations}
\begin{figure}[!htbp]
\centering
\includegraphics[width=\columnwidth]{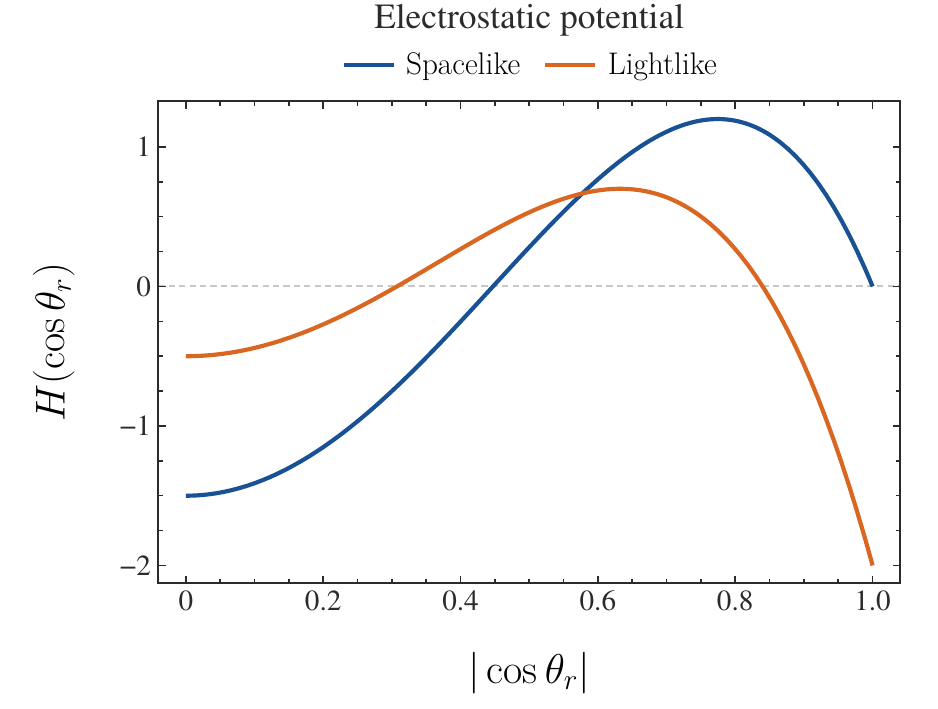}
\caption{Angular coefficient of the $g_{\rm st}/(4\pi r^3)$ correction to the potential of two separated charges for $|\mathbf u|=1$. The two curves show $H_{\rm s}$ (spacelike) and $H_{\mathrm{null}}$ (lightlike) from Eq.~\eqref{eq:angular-profiles} as functions of $|\cos\theta_r|$, where $\theta_r$ is the angle between the separation vector and the preferred axis.}
\label{fig:potential}
\end{figure}

{At large separation, the fractional correction $g_{\rm st}H_\tau/r^2$ averages to zero over directions for every $\tau$.} The spacelike correction changes sign at $c^2=1/5$ and vanishes on the axis. The lightlike correction is negative on the axis and in the transverse plane for $g>0$, with a positive interval between them, as shown in Fig.~\ref{fig:potential}. In bumblebee gravity with independent metric and connection, the spacelike interaction already contains a quadrupole in its $1/r$ term~\cite{araujo2026non}. The two extra derivatives in our action fix the shorter $1/r^3$ range and the quartic momentum dependence supplies an additional $P_4$ component. Borges and Ferrari~\cite{BorgesFerrari2022} obtained a contact term and an $r^{-3}$ quadrupole at second order in a dimension five CPT odd interaction. Both terms occur at first order in $g$ in our potential, together with the rank four contribution. The difference $H_{\mathrm{null}}-H_{\rm s}=-2P_2(c)=1-3c^2$ has the angular dependence of two parallel electric dipoles in Maxwell theory~\cite{Jackson1998}. At $c^2=1/3$ this difference vanishes and both profiles equal $2/3$.

The rank four moment of a localized charge distribution in Maxwell theory produces a $P_4/r^5$ potential~\cite{Jackson1998}. The slower $P_4/r^3$ decay for a point charge identifies the Green function as the origin of this angular structure.

At $\tau=3/5$, the contact term vanishes and both angular terms survive. At $\tau=6/7$, the contact coefficient is $h_\tau=3/35$ and the potential correction is
\begin{equation}
 \delta V=\frac{3g_{\rm st}}{35}\delta^3(\mathbf r)
 -\frac{3g_{\rm st}}{7\pi}\operatorname{pv}
 \frac{P_4(c)}{r^3}.
\end{equation}
The two angular coefficients have the same sign for $6/7<\tau\le1$, a range that includes both spacelike and lightlike vectors.

\begin{figure}[!htbp]
\centering
\includegraphics[width=\columnwidth]{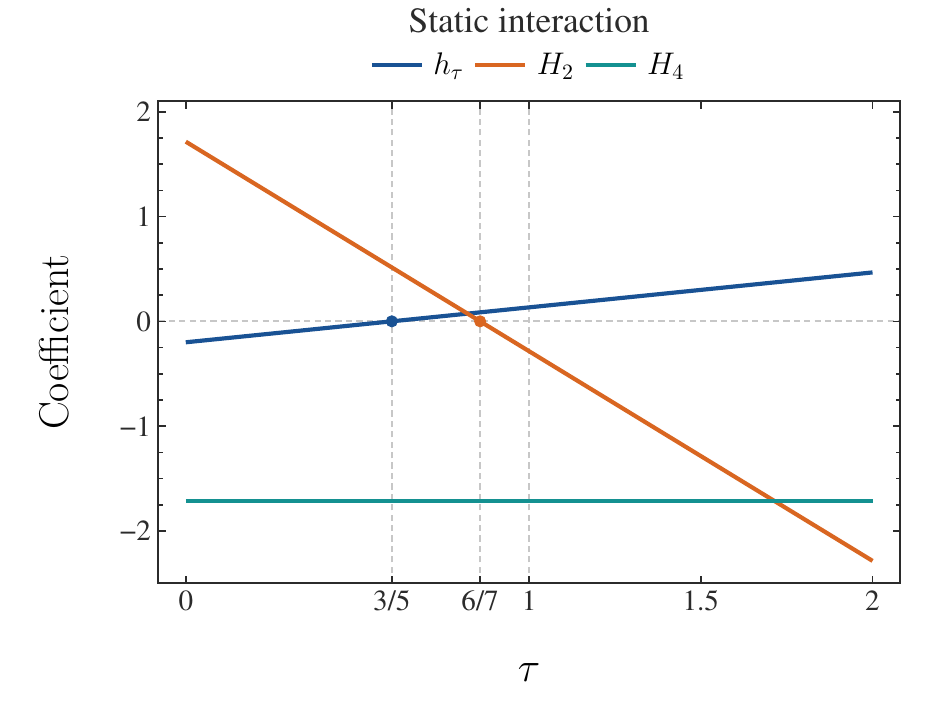}
\caption{{Contact coefficient $h_\tau$ and angular coefficients $H_2$ and $H_4$ as functions of $\tau$. The vertical lines mark the contact zero at $3/5$, the quadrupole zero at $6/7$ and the lightlike case at $1$.}}
\label{fig:generic-coefficients}
\end{figure}

Table~\ref{tab:responses} collects the coefficients of the photon and static responses. The spacelike and lightlike backgrounds have the same $P_4$ coefficient, $-12/7$. The time component of the lightlike vector reverses the signs of both the contact term and the quadrupole. {Figure~\ref{fig:generic-coefficients} gives the coefficients for arbitrary $\tau$.}
\begin{table}[!htbp]
\caption{Leading angular responses in the three representative frames with $U=1$. The radial group speed shift is $3gp^2a^4/2$, where $a=u^0-\mathbf u\cdot\mathbf n$ and $c_\theta$ is the cosine of the angle between the wave vector and the spatial axis in the anisotropic frames. The contact coefficient $h$ and the angular coefficients $H_2$, $H_4$ enter the potential as $V-V_{\rm C}=g h\delta^3(\mathbf r)+g(H_2P_2+H_4P_4)/(4\pi r^3)$, with the distributional prescription of Eq.~\eqref{eq:contact-multipoles}.}
\label{tab:responses}
\centering
\renewcommand{\arraystretch}{1.2}
\small
\setlength{\tabcolsep}{3pt}
\begin{tabular}{lcccc}
\toprule
Background & $a^4$ & $h$ & $H_2$ & $H_4$ \\
\midrule
Timelike & $1$ & $0$ & $0$ & $0$ \\
Spacelike & $c_\theta^4$ & $-1/5$ & $12/7$ & $-12/7$ \\
Lightlike & $(1-c_\theta)^4$ & $2/15$ & $-2/7$ & $-12/7$ \\
\bottomrule
\end{tabular}
\end{table}


Static exchange and spectroscopy probe $\tau$ in the laboratory frame. A boost preserves the sign of $u^2$, while $\tau$ generally changes. For a lightlike vector, $\tau=1$ in every frame. A boost can give a purely spatial vector a time component. For a unit timelike vector boosted from rest at speed $\beta\ll1$, $U=O(\beta)$. The contact and quadrupole terms then scale as $g\beta^2$ and the term of rank four as $g\beta^4$. Observer Lorentz transformations relate the laboratory and astrophysical values of $u^\mu$ to its equatorial components in the frame centered on the Sun. It is important to  note that relative boosts of order $10^{-4}$ to $10^{-3}$ between laboratory and astrophysical frames can, in other words, generate the leading signal for a term that vanishes in the rest frame.

\section{Elastic scattering}\label{sec:scattering}

\subsection{Differential cross section}

\begin{figure}[!htbp]
\centering
\includegraphics[width=\columnwidth]{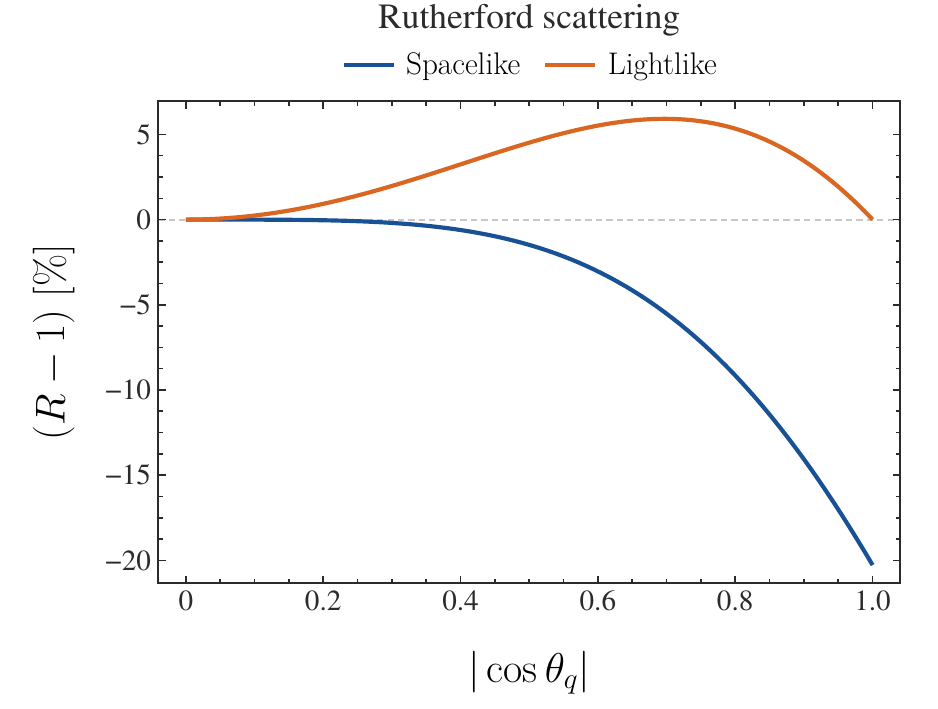}
\caption{Percentage change $100(R-1)$ in the Born differential cross section relative to Rutherford scattering at $gq^2=0.12$. The horizontal coordinate is $|\cos\theta_q|$, where $\theta_q$ is the angle between the momentum transfer and the preferred spatial axis, so $|\cos\theta_q|=|\mu|$. We evaluate $R_{\rm s}$ (spacelike) and $R_{\mathrm{null}}$ (lightlike) using the unexpanded static kernels for unit backgrounds.}
\label{fig:scattering}
\end{figure}

Let $m_{\rm r}$ be the reduced mass of the two charges and $\kappa$ the magnitude of their relative momentum in the center of mass frame. We consider two distinguishable, minimally coupled charges, keep their leading nonrelativistic electric interaction and work in the first Born approximation, with $m_{\rm r}|e_1e_2|/(4\pi\kappa)\ll1$. For a scattering angle $\theta$, the transfer magnitude is $q=2\kappa\sin(\theta/2)$. Equations~\eqref{eq:static-ft} and~\eqref{eq:static-kernels} give the elastic scattering amplitude $f(\mathbf q)=-m_{\rm r}e_1e_2 G(\mathbf q)/(2\pi)$. The differential cross section is $\mathrm d\sigma/\mathrm d\Omega=|f|^2$, where $\mathrm d\Omega$ is the solid angle of the outgoing relative momentum. Changing the sign of one charge reverses the amplitude and preserves the cross section at this order. Define $R$ as the differential cross section divided by its Rutherford value $m_{\rm r}^{\,2}(e_1e_2)^2/(4\pi^2 q^4)$. In the three frames,
\begin{align}
 R_{\rm t}&=1,\qquad R_{\rm s}=\frac{1}{(1+x\mu^4)^2},\nonumber\\
 R_{\mathrm{null}}&=\left(\frac{1+x\mu^2}{1+x\mu^4}\right)^2,
 \qquad x=gq^2,\quad \mu=\hat{\mathbf q}\cdot\hat{\mathbf u}.
\end{align}
These ratios follow from the unexpanded kernels. {For $4|g|(|u^0|+U)^4\kappa^2\ll1$, the expansion $R_\tau=1+2g_{\rm st}q^2F_\tau(\mu)+O(g^2q^4)$ holds over the full angular range.} At positive $g$ the spacelike background suppresses scattering most strongly for parallel transfer. The lightlike background recovers the Rutherford value for both parallel and transverse transfer and enhances scattering at oblique angles. At fixed $q$ the lightlike excess peaks at $\mu^2=(1+\sqrt{1+x})^{-1}$, where $R_{\mathrm{null}}=(1+\sqrt{1+x})^2/4$. Therefore, at leading order the largest excess is $gq^2/2$ at $45^\circ$ to the preferred axis. Figure~\ref{fig:scattering} compares the two angular dependences. Reversing $g$ reverses both first order shifts. In all three cases the coefficient of the forward Coulomb singularity is the same.

\subsection{Angular acceptance and momentum transfer}

A beam generally makes an angle $\beta$ with the preferred axis. Write $s_\theta=\sin(\theta/2)$ and $d=\cos\beta$. Let $\phi$ be the azimuth of the outgoing relative momentum about the incoming beam, measured from the meridian containing $\mathbf u$. Taking $\mathbf q$ as outgoing minus incoming momentum gives $\mu=\sqrt{1-s_\theta^2}\,\sin\beta\cos\phi-s_\theta\cos\beta$. An average over $0\le\phi<2\pi$, denoted by $\langle\,\cdot\,\rangle_\phi$, gives $\langle P_\ell(\mu)\rangle_\phi=P_\ell(d)P_\ell(s_\theta)$ for even $\ell$. The same angular coefficients that fix the static multipoles can determine the dependence on beam orientation. The azimuthal mean of $F_\tau$ at $s=s_\theta$ is
\begin{align}
 B_\tau(s,d)={}&h_\tau+\left(\frac{2\tau}{3}-\frac47\right)P_2(d)P_2(s)\notag\\
 &-\frac{8}{35}P_4(d)P_4(s)
 =\langle F_\tau(\mu)\rangle_\phi .
 \label{eq:born-moments}
\end{align}
For a detector accepting $\theta\geq\theta_{\min}>0$, put $y=\sin(\theta_{\min}/2)$ and define the Rutherford normalization $A=m_{\rm r}^{\,2}(e_1e_2)^2/(64\pi^2\kappa^4)$. The cross section $\sigma_\tau$ integrated over this acceptance and the momentum transfer cross section $\sigma_{\rm tr}=\int(1-\cos\theta)\,\mathrm d\sigma$ become, through first order in ${g_{\rm st}}\kappa^2$,
\begin{align}
 \frac{\sigma_\tau}{4\pi A}
 &=y^{-2}-1+16{g_{\rm st}}\kappa^2\!\int_y^1\!\frac{\mathrm ds}{s}\,B_\tau(s,d),\notag\\
 \frac{\sigma_{{\rm tr},\tau}}{16\pi A}
 &=\ln\frac1y+8{g_{\rm st}}\kappa^2\!\int_y^1\!s\,\mathrm ds\,B_\tau(s,d).
 \label{eq:born-integrated}
\end{align}
At fixed $\tau$, let $b_j(d)$ be the coefficient of $s^{2j}$ in $B_\tau(s,d)$. The acceptance integrals become
\begin{align}
 \int_y^1\frac{\mathrm ds}{s}\,B_\tau
 &=b_0\ln\frac1y+\sum_{j=1}^2 b_j\frac{1-y^{2j}}{2j},\nonumber\\
 \int_y^1 s\,\mathrm ds\,B_\tau
 &=\sum_{j=0}^2 b_j\frac{1-y^{2j+2}}{2j+2}.
\end{align}
For an oblique beam $B_\tau(0,d)$ gives a subleading logarithm in $\sigma_\tau$, while its leading divergence remains $y^{-2}$. Weighting by the transferred momentum makes the Lorentz violating part finite as $y\to0$. In this limit, $\int_0^1s\,\mathrm ds\,B_\tau(s,d)$ is $-(3+6d^2-d^4)/48$ for the spacelike case and $(3+d^4)/48$ for the lightlike case.  Each recovers the Coulomb limit as $g\to0$.

An orientation difference removes the Coulomb contribution at any common angular acceptance. As in other searches for Lorentz violation with directed beams~\cite{ColladayCross2001}, this permits the angular dependence to be measured relative to the laboratory axis. At fixed beam energy and acceptance, define the normalized transport contrast for each background by
\begin{equation}
 U(\beta;y)=
 \frac{\sigma_{\rm tr}(\beta;y)-\sigma_{\rm tr}(\pi/2;y)}
      {\sigma_{\rm tr}(0;y)-\sigma_{\rm tr}(\pi/2;y)} .
\end{equation}
The differences have finite limits as $y\to0$. For a nonzero signal, their ratio is independent of $g$ to leading order. With $d=\cos\beta$, Eq.~\eqref{eq:born-integrated} gives
\begin{equation}
 U_{\rm s}(\beta;0)=\frac{6d^2-d^4}{5},\qquad
 U_{\mathrm{null}}(\beta;0)=d^4 .
 \label{eq:transport-shapes}
\end{equation}
The separation is largest at $\beta=45^\circ$, where the spacelike value is $0.55$ and the lightlike value is $0.25$.

For finite acceptance define $I_\ell(y)=\int_y^1 s P_\ell(s)\,\mathrm ds$. The quadrupole has weight $I_2=(1-y^2)(1+3y^2)/8$, while $I_4=(1-y^2)(35y^4-10y^2-1)/48$. Equation~\eqref{eq:born-moments} gives the full angular dependence at this order,
\begin{equation}
 U_\tau(\beta;y)=d^2+
 \frac{I_4\,d^2(1-d^2)}{(\tau-6/7)I_2-I_4/7}.
\end{equation}

For $\tau\ne5/6$ and $g_{\rm st}\ne0$, the limit $y\to0$ gives
\begin{equation}
 U_\tau(\beta;0)=\frac{(6\tau-6)d^2+d^4}{6\tau-5}.
\end{equation}
At $\tau=5/6$ the denominator vanishes in this limit, while the unnormalized difference remains finite.

\begin{figure}[!htbp]
\centering
\includegraphics[width=\columnwidth]{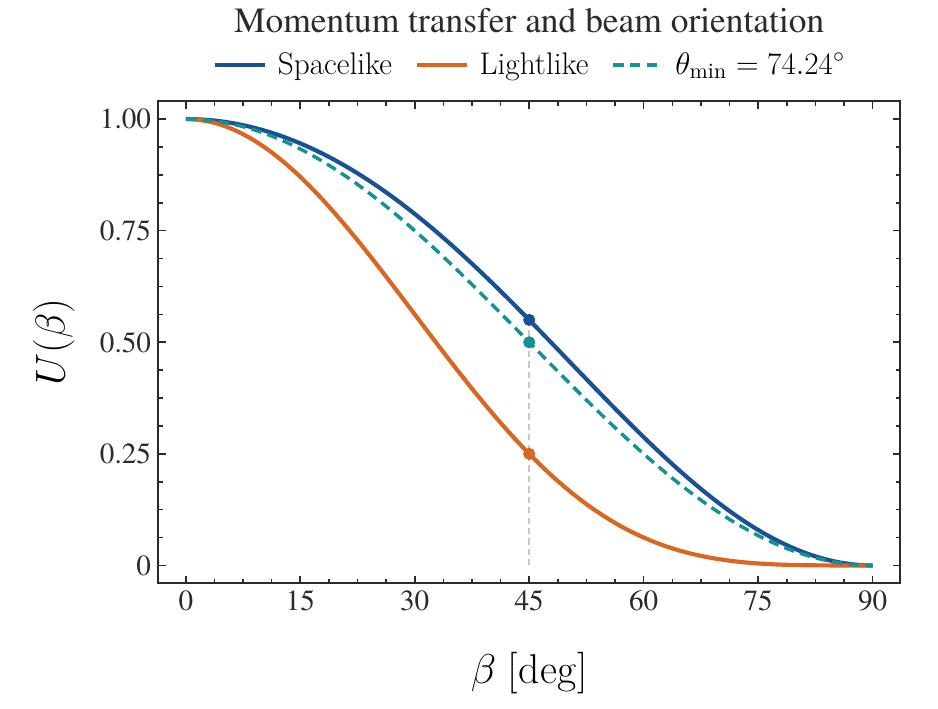}
\caption{Normalized transport contrast $U(\beta)=U(\beta;y)$ as a function of the angle $\beta$ between the incoming beam and the preferred axis, with $y=\sin(\theta_{\min}/2)$. The solid curves show $U_{\rm s}$ (spacelike) and $U_{\mathrm{null}}$ (lightlike) from Eq.~\eqref{eq:transport-shapes} in the limit $\theta_{\min}\to0$ with the same angular cutoff in all three measurements. The dashed curve gives the common quadrupole profile at $\theta_{\min}=74.24^\circ$. The points mark the three values at $\beta=45^\circ$.}
\label{fig:transport-contrast}
\end{figure}

The angular cut $y^2=(5+2\sqrt{15})/35$, or $\theta_{\min}=74.24^\circ$, isolates the quadrupole. At this cut, shown in Fig.~\ref{fig:transport-contrast}, $I_4=0$ and the orientation difference is proportional to $P_2(d)-P_2(0)$. {For $g_{\rm st}\ne0$ and $\tau\ne6/7$, the normalized contrast is $U=d^2$. At $\tau=6/7$, the orientation difference itself vanishes at this cut.} Before normalization the lightlike contrast is $-1/6$ of the spacelike one at equal $g$, since the respective quadrupole coefficients in Eq.~\eqref{eq:born-moments} are $2/21$ and $-4/7$. The same ratio occurs in the hydrogen $P$ splitting in Sec.~\ref{sec:bounds}.

\section{Hydrogen spectroscopy}\label{sec:bounds}

For an electron and a proton, the charge product is $e_1e_2=-4\pi\alpha_{\rm em}$, where $\alpha_{\rm em}$ is the fine structure constant. Their masses $m_e$ and $m_p$ determine the reduced mass $\mu_H=m_em_p/(m_e+m_p)$ and the Bohr radius $a_H=(\mu_H\alpha_{\rm em})^{-1}$. {For principal quantum number $n$, define the signed energy scale $X_n=g_{\rm st}\mu_H^3\alpha_{\rm em}^4/n^3$. We retain electrostatic exchange of one photon to first order in $g$, with $|g|(|u^0|+U)^4/a_H^2\ll1$. At $U=1$, the purely spatial and lightlike backgrounds correspond to $\tau=0$ and $1$, respectively.}

\subsection{Contact term and the proton radius}

The spherical symmetry of an $nS$ state isolates the contact term. Its Coulomb wave function $\psi_{nS}$ has probability density $|\psi_{nS}(0)|^2=1/(\pi n^3a_H^3)$ at the proton. {The $nS$ energy shift and the inferred squared proton radius are}

\begin{equation}
 \delta E_{nS}=-4X_n h_\tau,\qquad
 r_{p,\mathrm{eff}}^2=r_p^2-6g_{\rm st}h_\tau.
\end{equation}
At $\tau=3/5$, the leading diagonal electrostatic shift vanishes for every $nS$ level.

For the two representative anisotropic backgrounds the resulting energy shifts are
\begin{equation}
  (\delta E_{nS}^{\mathrm{s}},\delta E_{nS}^{\mathrm{null}})
      =X_n\left(\frac45,-\frac{8}{15}\right).
  \label{eq:atom-S}
\end{equation}
For $g>0$, the spacelike background weakens the binding of an $S$ state, whereas the lightlike background strengthens it. Both shifts have the same dependence on $n$ and $\mu_H$ as the leading finite size correction, $2\mu_H^3\alpha_{\rm em}^4 r_p^2/(3n^3)$, where $r_p$ is the proton root mean square charge radius~\cite{Eides2001}. The effective squared radius measured by $S$ levels is  $r_{p,\mathrm{eff}}^2=r_p^2+6g/5$ or $r_p^2-4g/5$, respectively. The larger reduced mass of muonic hydrogen amplifies both contributions by the same factor~\cite{Beyer2017,Antognini2013}.

\subsection{Two angular moments of the spectrum}

The orbital angular momentum $\ell$ and its projection $m$ label the spherical harmonic $Y_{\ell m}$. The letters $S$, $P$ and $D$ denote $\ell=0,1,2$, respectively. We first take the polar angle $\theta$ from the spatial background. The moment of order $L$ is $A_L(\ell,m)=\int\mathrm{d}\Omega\,|Y_{\ell m}|^2P_L(\cos\theta)$, where $\mathrm{d}\Omega$ is the element of solid angle and $P_L$ is the Legendre polynomial of degree $L$. For $\ell\geq1$, the Coulomb expectation of $r^{-3}$ is $1/[n^3 a_H^3 d_\ell]$, with $d_\ell=\ell(\ell+1/2)(\ell+1)$. The shifts are
\begin{equation}
\begin{aligned}
   \delta E_{n\ell m}^{\mathrm{s}}&=
       \frac{12X_n}{7d_\ell}\,(A_4-A_2),\\
   \delta E_{n\ell m}^{\mathrm{null}}&=
       \frac{2X_n}{7d_\ell}\,(A_2+6A_4),
\end{aligned}\label{eq:atom-lm}
\end{equation}
where $A_2$ and $A_4$ are evaluated in the orbital state $(\ell,m)$.

For arbitrary $\tau$, the orbital shift is
\begin{equation}
 \delta E_{n\ell m}=\frac{X_n}{d_\ell}
 \left[\left(2\tau-\frac{12}{7}\right)A_2
       +\frac{12}{7}A_4\right],\quad \ell\geq1 .
\end{equation}
For $P$ states this gives $\delta E_{n10}-\delta E_{n11}=-X_nH_2(\tau)/5$.

 These expressions also resolve the orbital degeneracy within a Coulomb shell. Axial symmetry preserves $m$, and the even angular moments couple orbitals of equal parity. For distinct values of $\ell$ at fixed $m$ and equal parity, $|\ell'-\ell|\geq2$ and the radial matrix element $\langle n\ell'|r^{-3}|n\ell\rangle$ vanishes by Coulomb radial orthogonality~\cite{Pasternack1962}. The average of either angular moment over the complete magnetic multiplet is zero.

The $P$ levels select the quadrupole, since $A_4(1,m)=0$. With $A_2(1,0)=2/5$ and $A_2(1,\pm1)=-1/5$, the orbital splitting $\delta E_{n10}-\delta E_{n11}$ is $-12X_n/35$ for the spacelike background and $2X_n/35$ for the lightlike background. The lightlike splitting is $-1/6$ of the spacelike splitting for the same $g$. The rank four contribution in Eq.~\eqref{eq:atom-lm} has the same coefficient in both backgrounds. The first orbital multiplet sensitive to the rank four term is $D$.

Let a laboratory magnetic field fix the quantization axis $\hat{\mathbf B}$. We take the Zeeman splitting to exceed the perturbation while remaining small compared with the relevant hyperfine intervals. The electronic angular momentum $J$ combines with the proton spin $I=1/2$ to give the total angular momentum $F$, with projection $M$ along $\hat{\mathbf B}$. We label the fine structure levels by $n\ell_J$. A diagonal tensor of rank $L$ acquires the orientation factor $P_L(\cos\chi)$, where $\chi$ is the angle between $\hat{\mathbf B}$ and the spatial background. Within a given multiplet, $E_M$ denotes the energy of sublevel $M$. The average $\bar E_M=(E_M+E_{-M})/2$ removes the linear Zeeman contribution.

In hydrogen $2P_{3/2}$ with $F=2$, the stretched state with $M=2$ has orbital projection $m_\ell=1$. Angular momentum addition gives the quadrupole expectation $(6-3M^2)/30$ for parallel axes. The background contribution to $\nu_P=(E_0-\bar E_2)/h$, where $h=2\pi\hbar$ converts an ordinary frequency to an energy, is
\begin{equation}
(\delta\nu_P^{\mathrm{s}},\delta\nu_P^{\mathrm{null}})
=\frac{X_2}{h}\left(-\frac8{35},\frac4{105}\right)
 P_2(\cos\chi).\label{eq:atomic-P}
\end{equation}

The quadrupole sets the signed amplitude of this frequency difference,
\begin{equation}
 A_P=-\frac{2X_2}{15h}H_2(\tau),\qquad
 \delta\nu_P=A_P P_2(\cos\chi).
\end{equation}

Using the hydrogen reduced mass~\cite{CODATA2022}, the two frequency coefficients are $-2.610$ and $+0.4350$~kHz, respectively, for $g=1~\mathrm{GeV}^{-2}$. The corresponding optical centroid weights the magnetic sublevels differently~\cite{Beyer2017,KosteleckyVargas2015}.

A second frequency combination isolates the common rank four term. In $nD_{5/2}$ with $F=3$, define $h\nu_D=3E_0-4\bar E_1+\bar E_2$. Its weights cancel the constant and $M^2$ contributions, including the quadrupole. For parallel axes the rank four moment is $(35M^4-335M^2+360)/3780$, fixed by $A_4(2,2)=1/21$ in the stretched state. Its weighted sum is $1/9$, giving
\begin{equation}
\delta\nu_D^{\mathrm{s}}=\delta\nu_D^{\mathrm{null}}
=\frac{4X_n}{315h}\,P_4(\cos\chi),\qquad n\geq3.
 \label{eq:atomic-D}
\end{equation}

Since $H_4$ is constant, $A_D=4X_n/(315h)$ for every $\tau$.

Let $A_P$ and $A_D$ denote the signed coefficients of $P_2(\cos\chi)$ and $P_4(\cos\chi)$ in these two frequency differences, measured in the same laboratory geometry. {For $U=1$ and $g\ne0$, the purely spatial and lightlike cases give}
\begin{equation}
 \frac{A_D}{A_P}=\left(\frac{2}{n}\right)^3
 \begin{cases}
 -1/18, & \text{spacelike},\\[1pt]
  1/3,  & \text{lightlike}.
 \end{cases}
\end{equation}
The reduced mass, the fine structure constant and $g$ cancel in this ratio. At $n=3$ it is $-4/243$ for a spacelike background and $8/81$ for a lightlike one. {For $g_{\rm st}\ne0$ and $A_P\ne0$, the general ratio is}

\begin{equation}
 \frac{A_D}{A_P}
=\left(\frac2n\right)^3\frac1{21\tau-18}.
 \label{eq:general-amplitude-ratio}
\end{equation}
The inverse relation,
\begin{equation}
 \tau=\frac1{21}
\left[18+\left(\frac2n\right)^3\frac{A_P}{A_D}\right],
\end{equation}
also holds at $\tau=6/7$, where $A_P=0$ and $A_D\ne0$. The relative sign of the two amplitudes distinguishes values of $\tau$ above and below $6/7$.

 For the lightlike case with $g>0$, the two Galactic rays in Sec.~\ref{sec:timing} also set the scale of the atomic effect. At zeroth order in the boost between the laboratory and Galactic frames, their combined limit gives $|A_P|\lesssim 2.9\times10^{-26}~\mathrm{Hz}$ {for $2P_{3/2}$ and $|A_D|\lesssim 2.8\times10^{-27}~\mathrm{Hz}$ for $3D_{5/2}$. }

\begin{figure}[!htbp]
\centering
\includegraphics[width=\columnwidth]{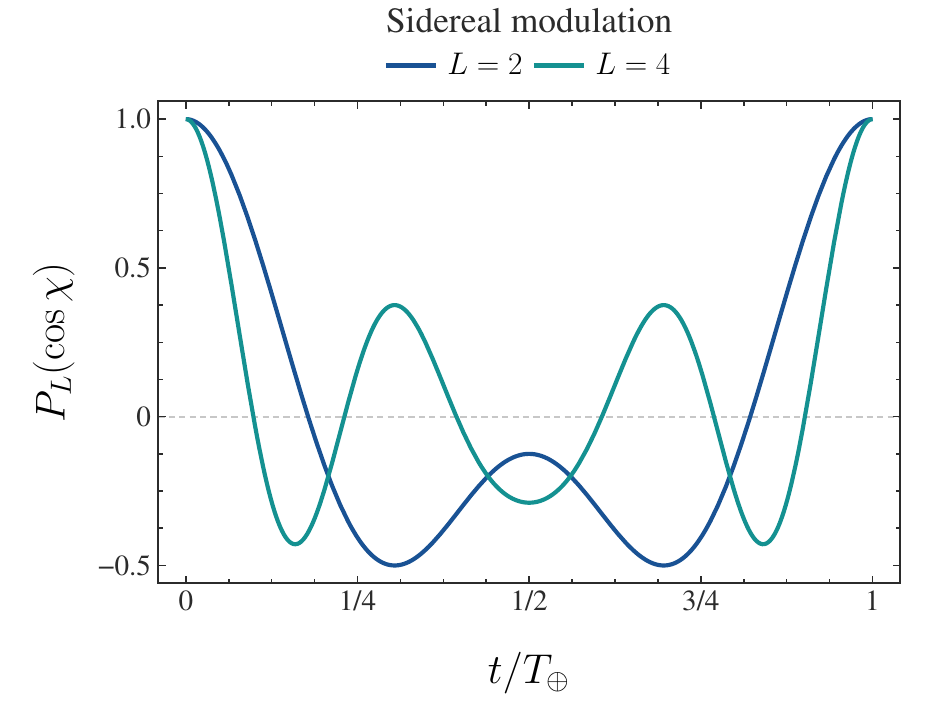}
\caption{Sidereal modulation of the hydrogen $P$ and $D$ frequency combinations. The curves give $P_L(\cos\chi)$ for Legendre degrees $L=2$ ($P$ states) and $L=4$ ($D$ states), where $\chi$ is the angle between the magnetic field and the preferred direction. Time $t$ is measured in units of the sidereal day $T_\oplus$. Both directions make $60^\circ$ with the terrestrial rotation axis and coincide at $t=0$. The signed amplitudes are given in Eqs.~\eqref{eq:atomic-P} and~\eqref{eq:atomic-D}.}
\label{fig:atoms}
\end{figure}

For uncoupled orbital $D$ states, the same combination with $M$ replaced by $m_\ell$ gives $4X_nP_4(\cos\chi)/(21h)$, fifteen times the hyperfine result. Let $i_B$ and $i_u$ be the inclinations of the magnetic field and preferred direction to the terrestrial rotation axis. As the Earth rotates, $\cos\chi=a+b\cos\phi$, where $a=\cos i_B\cos i_u$, $b=\sin i_B\sin i_u$, and the relative azimuth $\phi$ advances by $2\pi$ per sidereal day~\cite{KosteleckyVargas2015}. Trapped calcium and ytterbium ions have already been used to search for rotational anisotropy through the orientation of an electronic state~\cite{Pruttivarasin2015,Sanner2019}. In the present model the angular dependence enters through the photon exchanged by the charges. The hydrogen $D$ levels then provide access to a fourth sidereal harmonic, as illustrated in Fig.~\ref{fig:atoms}.

For harmonic number $j$, let $p_j$ and $d_j$ denote the signed coefficients of $\cos(j\phi)$ in $\nu_P$ and $\nu_D$, respectively. If the first harmonic of $\nu_P$ is present, either of its extrema fixes the phase origin for the even harmonics. The highest harmonics satisfy $d_4/p_2=(35/48)b^2 A_D/A_P$, so their relative sign gives the sign of $A_D/A_P$ whenever $b\ne0$. The harmonic amplitudes also yield the magnitude of this ratio. Expanding the two Legendre polynomials gives $p_1/p_2=4a/b$ at the chosen phase, and
\begin{equation}
 \frac{A_D}{A_P}=-\frac{2}{5p_2}
 \left[d_2-\left(4+\frac{3p_1^2}{2p_2^2}\right)d_4\right].
\end{equation}
Constant frequency offsets drop out of this combination. At $a=0$ the modulation contains even harmonics, and the azimuth of the preferred direction fixes the sign convention for $p_2$ and $d_2$. At $b=0$ the angle $\chi$ and both frequency shifts are constant over a sidereal day. {At $\tau=6/7$, the quadrupole vanishes. For $b\ne0$ and $g_{\rm st}\ne0$, the $D$ levels retain a fourth sidereal harmonic.}
\subsection{Constraints from measured hydrogen frequencies}
\label{sec:hydrogen-data}

To separate the contact interaction from the proton size, consider the elastic electric amplitude at low momentum transfer. Multiplying Eq.~\eqref{eq:static-kernel-eft} by the Sachs form factor $G_E(q^2)=1-q^2r_p^2/6+\cdots$ gives the apparent slope $r_{p,\mathrm{app}}^2(\mu)=r_p^2-6{g_{\rm st}}F_\tau(\mu)$. In an electron scattering measurement such as PRad~\cite{Xiong2019}, the acceptance and current kinematics determine how each transfer direction enters the fitted radius. An isotropic average gives exactly $-6{g_{\rm st}} h_\tau$, the shift in the squared radius inferred from $S$ levels in both electronic and muonic hydrogen~\cite{Antognini2013}.

Lattice quantum chromodynamics (QCD) provides the proton electric radius through a matrix element of the quark current, independently of the photon exchanged with the atomic lepton. Djukanovic \textit{et al.} obtained $r_{p,\mathrm{QCD}}^2=0.672(14)_{\mathrm{stat}}(18)_{\mathrm{syst}}~\mathrm{fm}^2$, where the two uncertainties are statistical and systematic, respectively~\cite{Djukanovic2024D,Djukanovic2024L}. We match this value at leading electromagnetic order with a conventional hadronic current in the isospin limit. The measured $2S_{1/2}^{F=0}$ to $2P_{1/2}^{F=1}$ interval in ordinary hydrogen is $909.8717(32)$~MHz and gives $r_{p,\mathrm{app}}=0.833(10)$~fm~\cite{Bezginov2019}. At leading order in hyperfine mixing, both electronic levels have $J=1/2$ and their diagonal moments of ranks two and four vanish. The difference of squared radii is $0.0219(282)~\mathrm{fm}^2$. Applying Eq.~\eqref{eq:atom-S}, adding the independent quoted errors in quadrature and using a Gaussian interval of $1.96$ standard deviations gives
\begin{equation}
 \begin{aligned}
 -0.72&<g/\mathrm{GeV}^{-2}<1.65 &&(\text{spacelike}),\\
 -2.48&<g/\mathrm{GeV}^{-2}<1.07 &&(\text{lightlike}).
 \end{aligned}
\end{equation}
An increase of $0.010~\mathrm{fm}^2$ in the input proton radius squared shifts the inferred $g$ by $-0.21~\mathrm{GeV}^{-2}$ in the spacelike case and $+0.32~\mathrm{GeV}^{-2}$ in the lightlike case. These intervals apply to the single photon coefficient $g$. More generally, spectroscopy measures the sum of spin independent contact contributions with the same $n^{-3}$ dependence~\cite{HillPaz2011}. The $1S$--$3S$ and $1S$--$2S$ frequencies isolate this dependence and give $r_{p,\mathrm{app}}=0.8482(38)$~fm~\cite{Grinin2020}. Relative to the same lattice input this corresponds to $g=(1.02\pm0.51)~\mathrm{GeV}^{-2}$ or $(-1.52\pm0.76)~\mathrm{GeV}^{-2}$, respectively. For this choice of radius, the optical value lies about two standard deviations above the lattice value. The lattice radius supplies a common uncertainty in the Lamb and optical determinations.

The electronic hydrogen measurements constrain $g_{\rm st}h_\tau$. In muonic hydrogen, the transitions used to extract $r_{p,\mathrm{app}}=0.84087(39)~\mathrm{fm}$ end in $2P_{3/2}$ levels~\cite{Antognini2013}. If their quadrupole contribution averages to zero, comparison with the same lattice radius gives the following 95\% Gaussian intervals for the contact interaction,
\begin{equation}
 \begin{aligned}
 -0.21&<g/\mathrm{GeV}^{-2}<1.71 &&(\tau=0,U=1),\\
 -2.56&<g/\mathrm{GeV}^{-2}<0.31 &&(\tau=1,U=1).
 \end{aligned}
\end{equation}

The measured $4P$ and $6P$ fine structure intervals test the quadrupole independently of the proton radius~\cite{Beyer2017,Maisenbacher2026}. In each experiment, linearly polarized light drove the common $2S_{1/2}^{F=0},M=0$ level to $nP_{1/2}^{F=1},M=0$ and $nP_{3/2}^{F=1},M=0$. The initial contact shift cancels in the difference. With the laser polarization as axis, the upper levels have orbital quadrupole moments $0$ and $1/5$ to leading order in hyperfine mixing. In the $J=3/2$ state the probability of $m_\ell=0$ is $2/3$, with the remaining $1/3$ in the two $|m_\ell|=1$ components. For $6P$, hyperfine mixing between the two fine structure levels changes the frequency coefficient for parallel axes by less than $0.3\%$~\cite{JentschuraAdhikari2017,Maisenbacher2026}.

For a fixed laser polarization, the shift of the $nP_{3/2}$ to $nP_{1/2}$ frequency difference is $\delta\nu_{3/2-1/2}=(X_n/h)\,c_{\rm fs}P_2(\cos\chi)$ by Eq.~\eqref{eq:atom-lm}, where $\chi$ is the angle between the polarization and the preferred axis. The fine structure coefficient $c_{\rm fs}$ is $-4/35$ for the spacelike background and $2/105$ for the lightlike one. {For arbitrary $\tau$, $c_{\rm fs}=-H_2(\tau)/15$ and the splitting probes $g_{\rm st}H_2(\tau)\mathcal P_n$. We quote the bounds for the two unit backgrounds.} Each measured splitting constrains $g\mathcal P_n$, where $\mathcal P_n$ is the effective quadrupole projection of the $nP_{3/2}$ line. For ideal state preparation, it is the mean of $P_2(\cos\chi)$ over the experimental polarizations and sidereal phases, with weights set by the fluorescence response. For laser angular frequency $\omega$ and photon direction $\hat{\mathbf k}$, the fractional change in the single photon recoil is $-g\omega^2(u^0-\mathbf u\cdot\hat{\mathbf k})^4$ from Eq.~\eqref{eq:photonEFT}. For $\omega=3$ eV and $|g|=10^3~\mathrm{GeV}^{-2}$, this changes the hydrogen recoil frequency by less than $2\times10^{-7}$~Hz. Table~\ref{tab:hydrogen-P-data} gives the intervals for the two experimental geometries. The smaller line center uncertainty of the $6P$ measurement~\cite{MaisenbacherData2026} offsets the $n^{-3}$ decrease of the quadrupole response and gives bounds comparable to those for $4P$.

\begin{table}[tbp]
\centering
\caption{Hydrogen fine structure residuals and approximate Gaussian $95\%$ intervals on $g\mathcal P_n$ in $\mathrm{GeV}^{-2}$. The residual $\delta\nu_{\mathrm{obs}}=\nu_{\mathrm{exp}}-\nu_{\mathrm{QED}}$ compares the measured and quantum electrodynamics (QED) values of the upper $F=1$ frequency splitting. The input uncertainties are one standard deviation.}
\label{tab:hydrogen-P-data}
\small
\setlength{\tabcolsep}{3pt}
\begin{tabular}{lccc}
\toprule
Level & $\delta\nu_{\mathrm{obs}}$ (kHz) & Spacelike & Lightlike\\
\midrule
$4P$~\cite{Beyer2017} & $+2.4(4.3)$ & $[-66.4,37.0]$ & $[-222,398]$\\
$6P$~\cite{Maisenbacher2026} & $+0.11(97)$ & $[-41.6,37.1]$ & $[-222,250]$\\
\bottomrule
\end{tabular}
\end{table}
\section{Spectroscopy of leptonic atoms}\label{sec:leptonic}

Muonium and positronium are purely leptonic probes of photon exchange. In muonium an electron and a positive muon exchange photons. In positronium the electron and positron can also annihilate into a virtual photon, so its spectrum probes a second component of the propagator.
\subsection{Muonium}\label{sec:muonium}

The muonium $S$ levels directly probe the contact term in Eq.~\eqref{eq:atom-S}~\cite{FrugiuelePeset2022}. The electron and muon masses $m_e$ and $m_\mu$ give the reduced mass $\mu_{\rm Mu}=m_e m_\mu/(m_e+m_\mu)$. The shift of the optical interval $h\nu_{12}=E(2S)-E(1S)$ is
\begin{equation}
 h\,\delta\nu_{12}=g\mu_{\rm Mu}^3\alpha_{\rm em}^4
 \begin{cases}
 -7/10,&\text{spacelike},\nonumber\\
 +7/15,&\text{lightlike}
 \end{cases},
\end{equation}
where $\delta\nu_{12}$ is the change from the conventional frequency. The isotropy of the two $S$ states makes this shift independent of the direction of the background.

For arbitrary $\tau$, the contact term gives the optical and Lamb frequency shifts
\begin{align}
 h\,\delta\nu_{12}&=\frac72 g_{\rm st}h_\tau
       \mu_{\rm Mu}^3\alpha_{\rm em}^4,\nonumber\\
 h\,\delta\nu_{\rm L}&=-\frac12g_{\rm st}h_\tau
       \mu_{\rm Mu}^3\alpha_{\rm em}^4.
\end{align}

Meyer \textit{et al.} measured the hyperfine centroid at $2\,455\,528\,941.0(9.8)~\mathrm{MHz}$~\cite{Meyer2000Mu}. The updated calculation gives $2\,455\,528\,935.2(1.4)~\mathrm{MHz}$ using $m_\mu/m_e=206.768277(24)$ from magnetic resonance~\cite{Liu1999Mu,Cortinovis2023Mu}. The magnetic resonance determination of the mass ratio is independent of the optical interval, and the spin independent contact shift cancels between its ground state hyperfine sublevels. {In a hydrogen fit to the proton radius and Rydberg constant, the leading contact shift enters entirely through the squared radius. } With the external Rydberg constant and conventional lepton sector used in the optical prediction, the experimental excess is $5.8\pm9.9~\mathrm{MHz}$. Treating the quoted uncertainties as independent and Gaussian gives the approximate $95\%$ intervals $-399<g/\mathrm{GeV}^{-2}<216$ for a spacelike background and $-324<g/\mathrm{GeV}^{-2}<598$ for a lightlike one. For either sign of $g$, the optical interval gives $M_*\gtrsim50~\mathrm{MeV}$ for a spacelike background and $41~\mathrm{MeV}$ for a lightlike one.

The $2S_{1/2}$--$2P_{1/2}$ Lamb shift offers a separate comparison. The microwave measurements resolve transitions from the $2S$ hyperfine levels $F=1$ and $F=0$ to the $2P$ level $F=1$ and use calculated hyperfine intervals to infer the Lamb shift~\cite{Ohayon2022Mu,Janka2022Mu}. At leading order in hyperfine mixing, the electrostatic correction to $2P_{1/2}$ vanishes. Its wave function vanishes at the origin and a rank two orbital tensor has zero diagonal matrix element at $j=1/2$. In this manner, $\delta\nu_{12}=-7\,\delta\nu_{\rm L}$ for both backgrounds, where $\delta\nu_{\rm L}$ is the shift of the Lamb frequency $[E(2S_{1/2})-E(2P_{1/2})]/h$. Ohayon \textit{et al.} obtained $1047.2(2.3)_{\rm stat}(1.1)_{\rm syst}~\mathrm{MHz}$, with statistical and systematic uncertainties, compared with $1047.498(2)~\mathrm{MHz}$ from QED~\cite{Ohayon2022Mu,Blumer2026Mu}. A separate hyperfine transition gave $1045.5(6.8)~\mathrm{MHz}$~\cite{Janka2022Mu}. The optical interval gives the tighter bound on $g$, and the Lamb interval tests the same contact interaction with the opposite sign.
\subsection{Positronium and virtual annihilation}\label{sec:positronium}

In positronium, an $nS$ triplet state with total spin one can annihilate into a virtual photon and return to the bound state. The energy carried by this photon is $2m_e$ at leading order in $\alpha_{\rm em}$, even for an atom at rest. This finite energy makes the triplet sensitive to a timelike background even when the static potential is Coulombic.

In the atomic rest frame the annihilation current has $J^0=0$. At $k^\mu=(2m_e,\mathbf0)$, Eq.~\eqref{eq:saturated} gives the spatial exchange matrix, normalized to its Maxwell value,
\begin{equation}
 \begin{split}
 (2m_e)^2 G_{ij}={}&\delta_{ij}+4gm_e^2\bigl[(u^0)^4\delta_{ij}\\
 &\qquad{}-(u^0)^2u_i u_j\bigr]+O(g^2m_e^4),
 \end{split}
 \label{eq:Ps-annihilator}
\end{equation}
where $i,j=1,2,3$ label Cartesian components, $\delta_{ij}$ is the Kronecker delta and $u_i$ is the $i$th component of $\mathbf u$. The ordinary one photon annihilation contact interaction is $2\pi\alpha_{\rm em}\delta^3(\mathbf r)/m_e^2$ in the triplet and vanishes in the spin zero singlet~\cite{HoangPs1997}. Its triplet expectation is $m_e\alpha_{\rm em}^4/(4n^3)$. Contracting Eq.~\eqref{eq:Ps-annihilator} with the spin one polarization and adding the static shift in Eq.~\eqref{eq:atom-S}, with positronium reduced mass $m_e/2$, gives
\begin{align}
 \delta E_{n,\mathrm{trip}}&=C\,X_n^{\rm Ps},
 &X_n^{\rm Ps}&=\frac{g(m_e/2)^3\alpha_{\rm em}^4}{n^3},\nonumber\\
 C_{\rm t}&=8,\qquad C_{\rm s}=\frac45,
 &C_{\mathrm{null}}&=8(1-f)-\frac8{15},
\end{align}
where $\delta E_{n,\mathrm{trip}}$ is the shift of the $nS$ triplet, $X_n^{\rm Ps}$ sets the energy scale and the dimensionless coefficient $C$ takes the values $C_{\rm t}$, $C_{\rm s}$ and $C_{\mathrm{null}}$ for the timelike, spacelike and lightlike backgrounds, respectively. For a pure triplet with unit spin polarization $\boldsymbol\epsilon$, $f=|\hat{\mathbf u}\cdot\boldsymbol\epsilon|^2$ is the polarization fraction along the preferred spatial axis. For an unresolved line it is the corresponding average over the magnetic sublevels with their observed weights, assuming equal spin weights in the two principal levels. The lightlike annihilation correction vanishes for spin polarization along $\hat{\mathbf u}$ and is largest for either transverse polarization. A uniformly populated triplet centroid gives $f=1/3$ and $C_{\mathrm{null}}=24/5$. The magnetic sublevel populations set the optical response for a lightlike background. The timelike and spacelike coefficients apply to every spin population.

For arbitrary $u^\mu$, the triplet coefficient and hyperfine shift are
\begin{align}
 C={}&8[(u^0)^4-(u^0)^2U^2 f]\nonumber\\
 &-4[(u^0)^2U^2/3-U^4/5],\\
 h\,\delta\nu_{\rm hfs}={}&8X_1^{\rm Ps}
      [(u^0)^4-(u^0)^2U^2f].
\end{align}
At $U=0$, the term proportional to $U^2f$ vanishes.

For the optical transition $1^3S_1$ to $2^3S_1$ between the two lowest triplet levels with zero orbital angular momentum, $h\delta\nu_{12}=-7CX_1^{\rm Ps}/8$. At fixed conventional masses and $\alpha_{\rm em}$~\cite{CODATA2022}, the slopes $\delta\nu_{12}/g$ for the timelike and spacelike backgrounds are $-0.08005$ and $-0.008005~\mathrm{MHz}$ per $\mathrm{GeV}^{-2}$, respectively. The QED interval is $1\,233\,607\,222.12(58)~\mathrm{MHz}$~\cite{CzarneckiPs1999,AdkinsPs2022}. The two continuous wave measurements give $1\,233\,607\,216.4(3.2)~\mathrm{MHz}$~\cite{FeePs1993} and $1\,233\,607\,224.1(6.0)~\mathrm{MHz}$~\cite{BorgesPs2026}. Their published mean is $1\,233\,607\,218.1(2.8)~\mathrm{MHz}$~\cite{BorgesPs2026}.

\begin{figure}[!htbp]
\centering
\includegraphics[width=\columnwidth]{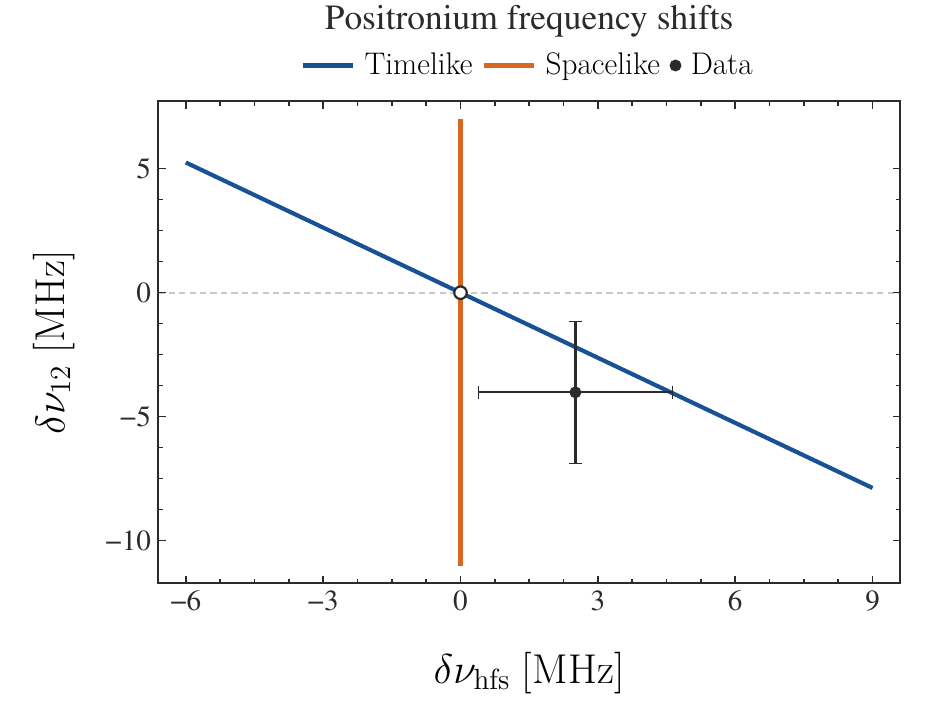}
\caption{Positronium frequency shifts in MHz. The horizontal axis gives the ground state hyperfine shift $\delta\nu_{\rm hfs}$ and the vertical axis the optical shift $\delta\nu_{12}$. The open circle marks conventional QED. The filled point uses the published $1S$--$2S$ mean and the hyperfine measurement of Ishida et al., each relative to its QED prediction~\cite{BorgesPs2026,IshidaPs2014,AdkinsPs2022}. The horizontal and vertical bars give the separate one standard deviation uncertainties. Varying $g$ moves the timelike prediction along a line of slope $-7/8$. For a spacelike background, the optical shift varies with $g$ and the hyperfine shift stays zero at this order.}
\label{fig:ps-frequencies}
\end{figure}

The ground state hyperfine interval, $h\nu_{\rm hfs}=E(1^3S_1)-E(1^1S_0)$, is the energy of the triplet relative to the singlet. Its shift $\delta\nu_{\rm hfs}$ isolates annihilation because the static exchange shift is identical in triplet and singlet states. In the timelike frame $h\delta\nu_{\rm hfs}=8X_1^{\rm Ps}$, whereas the spacelike background gives zero at this order. {For $u^0=0$, the magnetic exchange correction is of order $\alpha_{\rm em}^2$ times the characteristic annihilation shift of the dimension six operator.} In particular, for a timelike background the two positronium shifts satisfy $\delta\nu_{12}=-7\,\delta\nu_{\rm hfs}/8$ because the same annihilation term contributes to both. Ishida et al. obtained $203\,394.2\pm1.6_{\rm stat}\pm1.3_{\rm sys}~\mathrm{MHz}$ after accounting for positronium thermalization~\cite{IshidaPs2014}. The QED value is $203\,391.69(46)~\mathrm{MHz}$~\cite{AdkinsPs2022}. An earlier experimental average lies $2.6$ standard deviations below that measurement~\cite{IshidaPs2014}. Table~\ref{tab:Ps-bounds} gives the signed intervals. Figure~\ref{fig:ps-frequencies} gives each residual with its marginal uncertainty because the triplet ground state energy enters both QED predictions. The thermalization corrected measurement gives $|g|^{-1/2}>0.117~\mathrm{GeV}$ for either sign of the timelike coupling.

For conventional lepton masses and currents, the tree level expansion holds for $4m_e^2|g|\ll1$, with $u^\mu$ evaluated in the laboratory frame to leading order in the atomic velocity. An insertion on a Coulomb photon carrying atomic momentum scales as $g(m_e\alpha_{\rm em})^2$, and hard radiative corrections to the annihilation coefficient start one power of $\alpha_{\rm em}$ beyond tree level. The annihilation photon carries energy of order $m_e$, so its relative correction is of order $gm_e^2$.

\begin{table}[tbp]
\centering
\caption{Approximate $95\%$ intervals for the signed coupling $g$ in $\mathrm{GeV}^{-2}$ from the positronium optical and hyperfine frequencies. Each row uses the measured frequency minus QED, with the experimental and theoretical uncertainties added in quadrature and a two sided Gaussian factor of $1.96$. Endpoints are rounded outwards. The optical mean summarizes the two measurements directly above it.}
\label{tab:Ps-bounds}
\small
\setlength{\tabcolsep}{3pt}
\begin{tabular}{lcc}
\toprule
Measurement & Timelike & Spacelike \\
\midrule
Optical, 1993~\cite{FeePs1993} & $[-8.2,152]$ & $[-82,1511]$ \\
Optical, 2026~\cite{BorgesPs2026} & $[-173,123]$ & $[-1724,1229]$ \\
Published optical mean~\cite{BorgesPs2026} & $[-19.8,121]$ & $[-198,1203]$ \\
Hyperfine, 2014~\cite{IshidaPs2014} & $[-17.9,72.7]$ & Zero shift \\
\bottomrule
\end{tabular}
\end{table}
\FloatBarrier
\section{Directional limits from energetic photons}\label{sec:timing}

A photon traveling in the unit direction $\mathbf n$ probes $ga^4$, where $a=u^0-\mathbf u\cdot\mathbf n$. With the normalizations of Sec.~\ref{sec:dispersion}, $a^4$ equals $1$, $c_\theta^4$ or $(1-c_\theta)^4$ for a timelike, spacelike or lightlike background, respectively. For the latter two cases, $c_\theta$ is the cosine of the angle between $\mathbf n$ and the spatial background. Antipodal rays give identical shifts for a spacelike background. Along the axis of a lightlike background, the angular factor vanishes in one direction and reaches $16$ in the other.

The spherical coefficients of the nonbirefringent photon sector of the Standard Model Extension~\cite{ColladayKostelecky1998,KosteleckyMewes2009} refer to the direction of the source, $\hat{\mathbf s}=-\mathbf n$, in equatorial coordinates centered on the Sun. Matching the photon energy in Eq.~\eqref{eq:photonEFT} fixes the spherical coefficients $c^{(6)}_{(I)jm}$, where the superscript denotes mass dimension and the label $I$ denotes the polarization independent sector. The directional shift then fixes the expansion
\begin{equation}
 \sum_{j=0}^4\sum_{m=-j}^{j}Y_{jm}(\hat{\mathbf s})\,c^{(6)}_{(I)jm}
 =-\frac{g}{2}(u^0+\mathbf u\cdot\hat{\mathbf s})^4 ,
\end{equation}
where $Y_{jm}$ is the spherical harmonic of degree $j$ and azimuthal order $m$. With $v=|\mathbf u|$ and $Y_{00}=1/\sqrt{4\pi}$, projection on the monopole gives
\begin{equation}
 c^{(6)}_{(I)00}=-\sqrt{\pi}\,g
 \left[(u^0)^4+2(u^0)^2v^2+\frac{v^4}{5}\right].
\end{equation}

For $v>0$, set $x=\hat{\mathbf b}\cdot\hat{\mathbf s}$ and expand $(u^0+vx)^4=\sum_{j=0}^4 C_j P_j(x)$, where
\begin{align}
 C_0&=(u^0)^4+2(u^0)^2v^2+v^4/5,\nonumber\\
 C_1&=4(u^0)^3v+\tfrac{12}{5}u^0v^3,\nonumber\\
 C_2&=4(u^0)^2v^2+\tfrac47v^4,\nonumber\\
 C_3&=\tfrac85u^0v^3,\qquad C_4=\tfrac8{35}v^4.
\end{align}
The addition theorem gives the spherical coefficients
\begin{equation}
 c^{(6)}_{(I)jm}=-\frac{2\pi g}{2j+1}
    C_jY^*_{jm}(\hat{\mathbf b}).
 \label{eq:full-sme}
\end{equation}
Only even ranks contribute for $u^0=0$. In the timelike rest frame, $v=0$ and only the monopole survives. 

The monopole measures the sky average and is nonzero for every normalized spacelike or lightlike vector at $g\ne0$. Kislat and Krawczynski used active galaxies and other timing data to constrain all 25 real coefficients simultaneously~\cite{Kislat2015}. Subsequent work fitted spectral lags along 32 individual burst directions~\cite{WeiEtAl2022}. A global analysis of 65 data sets by Guerrero \textit{et al.} gave $-3.4<c^{(6)}_{(I)00}/(10^{-15}\,\mathrm{GeV}^{-2})<2.4$ at 95\% confidence with all 25 coefficients free~\cite{Guerrero2025}. For $M_*=|g|^{-1/2}$ the monopole alone gives lower limits of $(1.2,1.0)\times10^7~\mathrm{GeV}$ for the unit spacelike background and $(4.9,4.1)\times10^7~\mathrm{GeV}$ for the unit lightlike background, in the order $g<0$, $g>0$. These bounds apply for every orientation under the emission and statistical assumptions of that analysis.

\subsection{Arrival times}

Consider two photons emitted together by a source at redshift $z_s$. Let $t_h$ and $t_l$ be the observed arrival times at energies $E_h$ and $E_l$, respectively, with $E_h>E_l$. Assume the components of $u$ in a comoving orthonormal frame are constant along the unperturbed ray. Integrating the radial group velocity in Eq.~\eqref{eq:groupEFT} along the ray in a Friedmann background gives the arrival time difference~\cite{JacobPiran2008,KosteleckyMewes2008}
\begin{equation}
 t_h-t_l=-\frac32 g a^4(E_h^2-E_l^2)
 \int_0^{z_s}\frac{(1+z)^2}{H_{\rm cos}(z)}\,\mathrm d z ,
\end{equation}
where $z$ is the redshift along the ray and $H_{\rm cos}(z)$ is the Hubble expansion rate at that redshift. For fixed endpoints, the transverse group velocity changes the orientation of the wave normal at first order and the travel time at second order. The effective energy scale for a quadratic correction to the photon speed is $E_{\rm QG,2}=M_*/|a|^2$. Along a ray with $a=0$, both energies have the Maxwell travel time.

For the gamma ray burst (GRB) 090510, the Fermi Large Area Telescope analysis gave $E_{\rm QG,2}>1.3\times10^{11}~\mathrm{GeV}$ on the subluminal side at 95\% confidence for vanishing intrinsic spectral dispersion~\cite{Vasileiou2013}. For GRB~221009A, the likelihood analysis by the Large High Altitude Air Shower Observatory (LHAASO) gave $6.9\times10^{11}~\mathrm{GeV}$ for the subluminal sign ($g<0$) and $7.0\times10^{11}~\mathrm{GeV}$ for the superluminal sign ($g>0$) as 95\% lower limits~\cite{LHAASO2024}. In the timelike rest frame with $u^0=1$ these numbers apply directly to $M_*=|g|^{-1/2}$. For the spacelike and lightlike backgrounds, each burst constrains $M_*/|a|^2$ along its own ray under the emission assumptions of the corresponding analysis.

Atmospheric conversion provides a second test of subluminal dispersion. For an isotropic correction, suppression of Bethe--Heitler pair creation reduces the number of detected air showers~\cite{Rubtsov2012,Satunin2021}. Satunin modeled the Galactic flux, attenuation on the cosmic microwave background and atmospheric conversion with conventional electron kinematics~\cite{Satunin2021}. In the unit timelike normalization, the diffuse emission measured by Tibet-AS$\gamma$ gave $M_*>1.7\times10^{13}~\mathrm{GeV}$ at 95\% confidence.

\subsection{{Sky coverage of gamma ray bursts}}

Table~\ref{tab:burstsky} lists five GRB sight lines. We first derive conservative bounds from the four Fermi bursts. We then weight each direction by its timing limit and compare the bounds obtained with and without GRB~221009A observed by LHAASO. Let $\hat{\mathbf b}=\mathbf u/|\mathbf u|$ be the preferred spatial axis and $\mathbf n_i$ the photon propagation direction for burst $i$. The directional factor is $a_i=u^0-\mathbf u\cdot\mathbf n_i$. For either sign of $g$ the sky coverage factor $W$ gives
\begin{equation}
 W=\min_{\hat{\mathbf b}}\max_i |a_i|^2,
 \qquad M_*>W\min_i \mathcal{B}_i ,
 \label{eq:skycoverage}
\end{equation}
where $\mathcal{B}_i$ is the lower limit on $M_*/|a_i|^2$ at the confidence level quoted for burst $i$. For each orientation of the axis, at least one ray has $|a_i|^2\geq W$. Taking the smallest of the individually reported limits gives a conservative scale valid for every orientation.

\begin{table}[tbp]
\centering
\caption{{Fermi and LHAASO burst directions and lower limits} $\mathcal{B}_i$ on $E_{\rm QG,2}$ in units of $10^{10}~\mathrm{GeV}$ for the two signs of $g$. The source direction is given by its colatitude $\vartheta$ and right ascension $\varphi$, both in degrees. The photons travel in the opposite direction. Tables~V and VI of Ref.~\cite{Vasileiou2013} give the limits averaged over three timing methods, allowing for intrinsic spectral evolution, and the rounded source coordinates.{ For GRB~221009A we use the LHAASO timing limits from the MINOS fit and the KM2A sky position~\cite{LHAASO2024,LHAASO2023GRB221009A}.}}
\label{tab:burstsky}
\small
\setlength{\tabcolsep}{3pt}
\begin{tabular}{lccc}
\toprule
GRB & $(\vartheta,\varphi)$ & $g<0$ & $g>0$\\
\midrule
080916C & $(145^\circ,120^\circ)$ & 0.28 & 0.56\\
090510  & $(117^\circ,334^\circ)$ & 4.0  & 3.0 \\
090902B & $(63^\circ,265^\circ)$  & 0.58 & 1.1 \\
090926A & $(156^\circ,353^\circ)$ & 0.78 & 0.41\\
{221009A} & {$(70.17^\circ,288.26^\circ)$} & {69} & {70}\\
\bottomrule
\end{tabular}
\end{table}
For the four Fermi bursts and a unit spacelike vector, $|a_i|=|\hat{\mathbf b}\cdot\mathbf n_i|$.
The quantity $\sqrt{W}$ is the radius of the largest sphere centered at the origin inside the convex hull of the eight points $\pm\mathbf n_i$, giving $W=0.0924$. For a lightlike vector, $a_i=1-\hat{\mathbf b}\cdot\mathbf n_i$. The smallest spherical cap containing all four rays has angular radius $R$, which gives $W=(1-\cos R)^2=0.474$. For $g<0$, Eq.~\eqref{eq:skycoverage} gives $M_*\gtrsim2.6\times10^8~\mathrm{GeV}$ for the spacelike vector and $1.3\times10^9~\mathrm{GeV}$ for the lightlike vector. For $g>0$ the corresponding values are $3.8\times10^8$ and $1.9\times10^9~\mathrm{GeV}$. For a spacelike vector perpendicular to two rays, the other burst directions supply a finite projection.

Weighting each burst direction by its timing limit $\mathcal{B}_i$ gives
\begin{equation}
 M_*>\min_{\hat{\mathbf b}\in S^2}
 \max_i\bigl[\mathcal{B}_i|u^0-\mathbf u\cdot\mathbf n_i|^2\bigr].
 \label{eq:weighted-coverage}
\end{equation}
Using the coordinates in Table~\ref{tab:burstsky}, we minimize the expression in Eq.~\eqref{eq:weighted-coverage} over both angles of $\hat{\mathbf b}$ in independent runs of differential evolution. Adding GRB~221009A more than doubles the lightlike bound for either sign of $g$ (Table~\ref{tab:weighted-coverage}). If each of the $N$ source intervals has 95\% coverage under its timing assumptions, the union bound gives simultaneous coverage of at least $1-0.05N$, irrespective of correlations.

\begin{table}[!htb]
\centering
\small
\setlength{\tabcolsep}{3pt}
\caption{{Lower bounds on $M_*$ in GeV for every orientation of
the preferred axis. The first two numerical columns use four Fermi
bursts. The last also includes GRB~221009A.}}
\label{tab:weighted-coverage}
\begin{tabular}{@{}lcccc@{}}
\toprule
Background & Sign
& \shortstack{Four sources\\conservative}
& {\shortstack{Four sources\\weighted}}
& {\shortstack{Five sources\\weighted}}\\
\midrule
Spacelike & $g<0$ & $2.6\times10^8$ & {$4.2\times10^8$} & {$5.1\times10^8$}\\
Spacelike & $g>0$ & $3.8\times10^8$ & {$7.7\times10^8$} & {$8.4\times10^8$}\\
Lightlike & $g<0$ & $1.3\times10^9$ & {$2.4\times10^9$} & {$6.1\times10^9$}\\
Lightlike & $g>0$ & $1.9\times10^9$ & {$4.2\times10^9$} & {$1.1\times10^{10}$}\\
\bottomrule
\end{tabular}
\end{table}

\subsection{Pair creation and the orientation of a lightlike vector}

For $g>0$ a second test follows from photon survival. Kepuladze~\cite{Kepuladze2026} included the same quartic invariant $(u\cdot k)^4$ in a phenomenological dispersion law for photon decay into neutrinos. The electron pair threshold below follows from the relative photon and electron dispersion. With conventional electron and positron dispersion and additive four momentum, the minimum invariant mass of the pair is $2m_e$~\cite{Rubtsov2012}. At threshold the leptons share the spatial momentum equally. The threshold photon energy $E_{\rm th}$ satisfies $g a^4 E_{\rm th}^4\simeq 4m_e^2$ to leading order by Eq.~\eqref{eq:disp}. A measured lower limit $E_{\rm cut}^{\rm lim}$ on the spectral cutoff therefore gives $M_*/|a|^2>(E_{\rm cut}^{\rm lim})^2/(2m_e)$.
For LHAASO~J2032+4102 the reported 95\% lower limit $E_{\rm cut}^{\rm lim}=1.14~\mathrm{PeV}$ corresponds to $M_*/|a|^2>1.27\times10^{15}~\mathrm{GeV}$ in the pair decay channel~\cite{LHAASO2022}. The decay threshold sets the scale for positive $g$, while the arrival times probe either sign.

\begin{figure}[!htbp]
\centering
\includegraphics[width=\columnwidth]{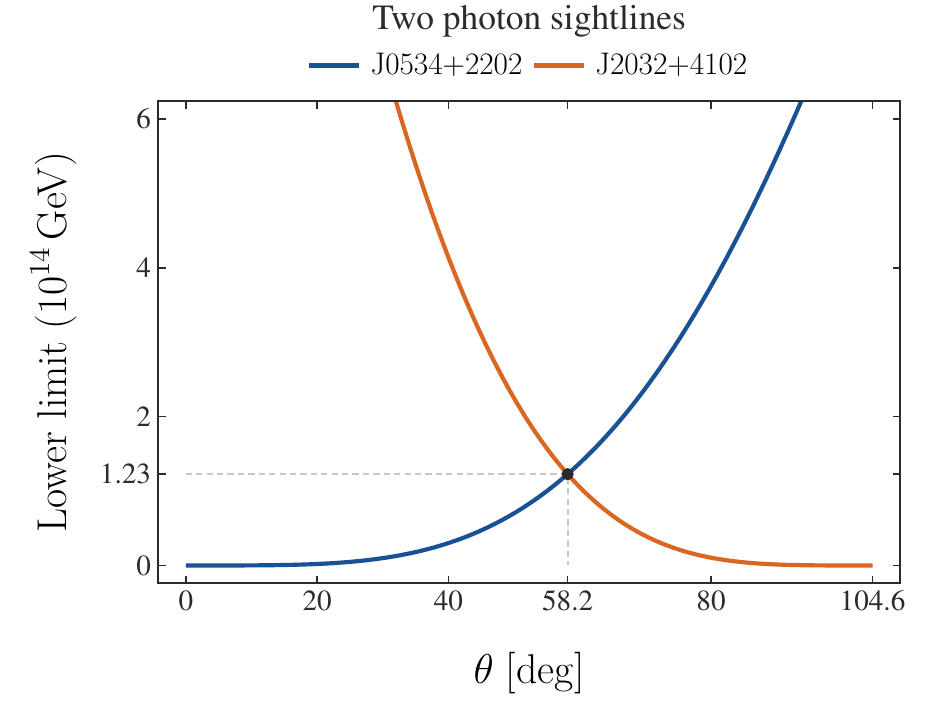}
\caption{Lower limits on $M_*$ from J0534+2202 and J2032+4102 for $g>0$ and a lightlike vector with $u^0=1$. The horizontal coordinate $\theta=\theta_1$ is measured in degrees from the first ray along the shorter arc joining the two ray directions. The vertical coordinate gives the lower limit on $M_*$ in units of $10^{14}~\mathrm{GeV}$. At $58.2^\circ$ the two curves meet. Their common value is the minimum of the combined bound over the entire sky.}
\label{fig:tworays}
\end{figure}

Two distinct Galactic rays suffice to bound $M_*$ for every orientation of a lightlike vector. Write $u=(1,\hat{\mathbf b})$ in the Galactic observer frame. A directional lower limit $\mathcal{B}_i$ implies $M_*>\mathcal{B}_i(1-\cos\theta_i)^2$, where $\theta_i$ is the angle from $\hat{\mathbf b}$ to ray $i$. If the rays are separated by $\psi$, their angles satisfy $\theta_1+\theta_2\geq\psi$. The larger of the two bounds reaches its minimum on the shorter arc joining the rays, where $\theta_1+\theta_2=\psi$ and the two bounds coincide. Writing $w_i=\mathcal{B}_i^{1/4}$, the equality $w_1\sin(\theta_1/2)=w_2\sin[(\psi-\theta_1)/2]$ gives
\begin{equation}
 M_*>\frac{4\mathcal{B}_1\mathcal{B}_2\sin^4(\psi/2)}
 {\big[w_1^2+w_2^2+2w_1w_2\cos(\psi/2)\big]^2}.
 \label{eq:two-sources}
\end{equation}
For equal directional limits $\mathcal{B}_1=\mathcal{B}_2=\mathcal{B}$, the lower bound on $M_*$ reduces to $\mathcal{B}[1-\cos(\psi/2)]^2$, which grows from zero for coincident rays to $\mathcal{B}$ for antipodal rays. LHAASO~J0534+2202 and J2032+4102 have $\psi=104.6^\circ$ and pair decay limits $\mathcal{B}_1=5.5\times10^{14}~\mathrm{GeV}$ and $\mathcal{B}_2=1.27\times10^{15}~\mathrm{GeV}$~\cite{LHAASO2021,LHAASO2022}. The nominal values in the LHAASO analysis give $M_*>1.23\times10^{14}~\mathrm{GeV}$ for every orientation of the lightlike background with $u^0=1$. Shifting both inputs downward by their quoted systematic uncertainties gives $1.10\times10^{14}~\mathrm{GeV}$. Figure~\ref{fig:tworays} shows where the two limits coincide. The intersection of the two individual 95\% limits in Eq.~\eqref{eq:two-sources} has at least 90\% simultaneous coverage under the statistical assumptions of the LHAASO analysis. For a spacelike vector the same two rays probe its component in their common plane.

\FloatBarrier
\subsection{{Lepton dispersion and photon splitting}}
For an isotropic coefficient $\eta_e$ of dimension six common to electrons and positrons, the lepton dispersion is $E_e^2=m_e^2+p_e^2+\eta_e p_e^4$. At the symmetric collinear threshold for photon decay, the photon momentum $p_{\rm th}$ satisfies
\begin{equation}
 \left(ga^4-\frac{\eta_e}{4}\right)p_{\rm th}^4
 \simeq4m_e^2.
\end{equation}
Photon survival then sets an upper bound on $ga^4-\eta_e/4$. The Galactic limits above correspond to $\eta_e=0$.

For photon splitting, $\gamma\to3\gamma$, LHAASO used observations of J2032+4102 to constrain the isotropic quadratic scale~\cite{LHAASO2022}. For $g>0$ and $a\ne0$, the coefficient of $p^4$ along this ray is $ga^4=(M_*/|a|^2)^{-2}$. If the splitting rate adopted by LHAASO applies at this directional scale with conventional electron dispersion, the 95\% lower limit becomes $M_*/|a|^2>2.21\times10^{16}~\mathrm{GeV}$. In QED the amplitude arises from a loop of charged particles. Applying the isotropic rate to our model requires checking the photon polarization sums and the phase space of the three outgoing photons in the anisotropic background. We therefore use only the pair decay limits in Eq.~\eqref{eq:two-sources}.

\section{Conclusions}\label{sec:conclusion}

We found that the two photon polarizations shared both the dispersion relation and the direction of the ray. For oblique propagation, the electric field polarized in the plane of the wave vector and the preferred axis acquired a longitudinal component. To first order in $g$, the signed angle between the ray and the wave vector was minus twice the tilt of that electric field out of the transverse plane. The two modes continuous with Maxwell theory governed low energy propagation. For a normalized timelike background with $g>0$, the unexpanded action also gave a longitudinal electric oscillator of negative energy at $\omega=1/\sqrt g$. {Its frequency coincided with $M_*$, outside the perturbative regime.}

{For $|\mathbf u|\ne0$, the static potential acquired a contact term and two angular terms proportional to $1/r^3$. The contact term vanished at $\tau=3/5$ and the quadrupole at $\tau=6/7$. At fixed $g_{\rm st}$ the coefficient of rank four was constant. The purely spatial and lightlike backgrounds therefore had opposite quadrupole signs.} This distinction appeared in both scattering and hydrogen. At a beam angle of $45^\circ$, the normalized transport contrast approached $0.55$ for the spacelike background and $0.25$ for the lightlike one as the common forward cutoff tended to zero. In the differential cross section for $g>0$, parallel momentum transfer gave the largest spacelike suppression and the Rutherford value for the lightlike background. The largest lightlike excess occurred near $45^\circ$ to the preferred axis at small momentum.

A lower scattering angle of $74.24^\circ$ isolated the quadrupole. At this acceptance the lightlike transport contrast before normalization was $-1/6$ of the spacelike contrast at equal coupling, precisely the ratio we obtained for the hydrogen $2P_{3/2}$ splitting. A weighted difference of $nD_{5/2}$ levels isolated the term of rank four. {With the sidereal phase fixed, the relative sign of the second harmonic in the $P$ levels and the fourth in the $D$ levels distinguished $\tau<6/7$ from $\tau>6/7$ whenever both harmonics were present. The ratio $A_D/A_P$ fixed $\tau$ independently of $g$ through Eq.~\eqref{eq:general-amplitude-ratio}. }

In hydrogen the contact interaction shifted the squared proton radius inferred from spectroscopy. Combining a radius from lattice QCD with the measured Lamb interval gave bounds on that shift. In muonium the optical and Lamb frequency shifts obeyed $\delta\nu_{12}=-7\,\delta\nu_{\rm L}$. Positronium probed an additional component of the propagator through a virtual photon of energy $2m_e$ in triplet annihilation. In the timelike rest frame Coulomb's law held exactly, while the ground state hyperfine interval probed $g$ through annihilation. The measurement corrected for positronium thermalization gave $M_*\gtrsim0.12~\mathrm{GeV}$ for either sign of $g$ at this order.

With conventional electron dispersion and $g>0$, photon survival along two Galactic rays gave $M_*\gtrsim1.2\times10^{14}~\mathrm{GeV}$ for every orientation of the normalized lightlike vector. We also combined the timing limits from four Fermi bursts and GRB~221009A. After minimizing over the orientation of the preferred axis, we obtained the weighted bounds in Table~\ref{tab:weighted-coverage}. For $g<0$ and $g>0$, respectively, the lower limits on $M_*$ were $5.1\times10^8$ and $8.4\times10^8~\mathrm{GeV}$ for the spacelike background and $6.1\times10^9$ and $1.1\times10^{10}~\mathrm{GeV}$ for the lightlike background. The inclusion of GRB~221009A more than doubled the lightlike bound for either sign of $g$ under the adopted timing assumptions.

\section*{Acknowledgments}
We thank CNPq and CAPES for partial financial support. A.~A.~Ara\'ujo Filho, M.~A.~Anacleto, F.~A.~Brito and E.~Passos acknowledge support from CNPq under grants: 309092/2022-1, 301683/2025–5, 150223/2025-0 and 304290/2020-3 and from the Para\'iba State Research Support Foundation (Universal-FAPESQ). E.~L.~C.~Cordeiro acknowledges support from FAPESQ under grant 586/2026.

\section*{Data Availability Statement}
The analytical expressions are given in the text. We used Mathematica for the symbolic calculations and numerical curves. 
\appendix
\section{Poles of the unexpanded propagator}\label{app:poles}

Following the conserved current test used for higher derivative electrodynamics in Ref.~\cite{ScatenaTurcati2014}, we compare the weight of each simple pole with its Maxwell value. For a simple pole at real frequency $\omega\ne0$, define its weight at fixed $\mathbf k$ by $R=2\omega\,\mathrm{Res}_{k^0=\omega}\mathcal A_J$, where the residue is the coefficient of $(k^0-\omega)^{-1}$ in the current exchange amplitude $\mathcal A_J$. For a pair at $\pm\omega$ in an amplitude even in $k^0$, this is the residue in $(k^0)^2$. For a background with normalization $U$ in the conventions of Sec.~\ref{sec:dispersion}, one replaces $g$ by $gU^4$ in the frame dependent expressions. 

\paragraph{Timelike background.}
In the rest frame of $u$, let $p=|\boldsymbol k|>0$ and decompose the current as $J^\mu=(J^0,\boldsymbol J)$, where $J^0$ is the charge density amplitude and $\boldsymbol J_T$ is the part of $\boldsymbol J$ perpendicular to $\boldsymbol k$. Current conservation gives
\begin{equation}
 \mathcal A_J=\frac{|\boldsymbol J_T|^2}{D}
 +\frac{|J^0|^2}{p^2(1-g\omega^2)}.
 \label{eq:timelike-exchange}
\end{equation}
For $g>0$ and $0<p<1/(2\sqrt g)$, the photon pole has weight $|\boldsymbol J_T|^2/\sqrt{1-4gp^2}$, while the upper transverse pole has the opposite weight. At $p=1/(2\sqrt g)$ the two transverse poles coalesce into a double pole at $\omega^2=1/(2g)$. The charge term in Eq.~\eqref{eq:timelike-exchange} has a separate pole at $\omega^2=1/g$, with residue $-|J^0|^2/(gp^2)$.

The origin of this last pole can be seen directly from the electric field. In Coulomb gauge the scalar potential $A^0$ gives a longitudinal electric field $\boldsymbol E_L=-i\boldsymbol k A^0$ and a vanishing magnetic field $\boldsymbol B_L$ for this mode. Up to a total time derivative, its free Lagrangian is $L_L=\tfrac12 p^2(|A^0|^2-g|\partial_t A^0|^2)$.
For $g>0$ this is an oscillator with negative energy and frequency $1/\sqrt g$. Its electric field is gauge invariant and its group velocity vanishes. At $p=0$ rotational symmetry makes all spatial directions equivalent. The spatial current couples as $|\boldsymbol J|^2/[\omega^2(1-g\omega^2)]$, so the coincident heavy frequencies produce a simple pole. For $g<0$ both the extra transverse solution and the longitudinal solution have imaginary frequencies, while the real photon pole has positive weight.

\paragraph{Spacelike background.}
Choose $u=(0,0,0,1)$ and $\boldsymbol k=(k_\perp,0,k_\parallel)$, where $k_\parallel=k_z$ and $k_\perp$ is the magnitude of the wave vector perpendicular to the preferred axis. In these coordinates $H=1+gk_\parallel^2$ is independent of energy. At a nonzero photon frequency $\omega^2=k_\perp^2+k_\parallel^2 H$, eliminating $J^0$ from Eq.~\eqref{eq:saturated} gives
\begin{equation}
 R=|J_y|^2+
 \frac{|k_\parallel H J_x-k_\perp J_z|^2}
 {H\omega^2},
 \label{eq:spacelike-residue}
\end{equation}
where $J_x,J_y,J_z$ are the Cartesian components of $\boldsymbol J$. For $H>0$, both polarizations have positive weight at every angle. Collinear propagation gives $R=|J_x|^2+|J_y|^2$ and recovers the Maxwell residue exactly. For $g<0$, the surface $H=0$ makes the quadratic operator singular at fixed longitudinal momentum for arbitrary energy. In the unexpanded theory the region $|g|k_\parallel^2>1$ admits imaginary frequencies. For sufficiently large $k_\perp$, the frequency is real in this region and the second term in Eq.~\eqref{eq:spacelike-residue} allows a polarization with negative weight.

\paragraph{Lightlike background.}
For $u=(1,0,0,1)$ one has $H=1$. All energy poles arise from $D$. On a root with $s\ne0$, define $\widetilde J^\mu=J^\mu-k^\mu(u\cdot J)/s$. Since $\widetilde J\cdot u=0$ and $k^2=g s^4$, the numerator of Eq.~\eqref{eq:saturated} is $-\widetilde J^*\!\cdot \widetilde J=|\widetilde J_x|^2+|\widetilde J_y|^2$. For a simple root of nonzero frequency with $s\ne0$, this gives
\begin{equation}
 R=\frac{\omega}{\omega-2g s^3}
 \left(|\widetilde J_x|^2+|\widetilde J_y|^2\right).
\end{equation}
For $g>0$, whenever two distinct positive roots exist, $D$ passes through zero with positive slope at the lower root and negative slope at the upper one. In this sense, their weights have opposite signs at every angle. For collinear propagation let $q=k_z$ be the signed axial momentum, so that $s=\omega-q$. On the protected root $s=0$, direct evaluation of Eq.~\eqref{eq:saturated} gives the Maxwell weight $J_T^2\equiv|J_x|^2+|J_y|^2$. The axial quartic factors as $D=s(s+2q-gs^3)$. For $g>0$ and $|q|\leq1/(3\sqrt{3g})$, the three nontrivial roots $\omega_j=q+s_j$ are
\begin{equation}
 \begin{gathered}
 s_j=\frac{2}{\sqrt{3g}}\cos\!\left[
 \frac{\arccos(3\sqrt{3g}\,q)-2\pi j}{3}\right],
 \\[-1pt] j=0,1,2.
 \end{gathered}
\end{equation}
At small positive $q$, $\omega_1=-q-8gq^3+O(g^2q^5)$, while $\omega_0$ and $\omega_2$ tend to $\pm1/\sqrt g$. For a simple nonzero root of the cubic with $s\ne0$, the identity $g s^3=s+2q$ gives $R=-\omega J_T^2/(\omega+2q)$. For $g>0$ and $0<|q|<1/(3\sqrt{3g})$, the two roots connected to Maxwell theory have positive weight and both heavy roots have negative weight. At the collision of two roots the derivative $\partial_\omega D$ vanishes. For $g<0$, strict convexity gives opposite slopes at the two real roots. At low momentum their frequencies have opposite signs, so both weights are positive. If $|g|k_z^4>p^2$, the zero frequency value $D(0,\mathbf k)$ becomes positive and both roots have the same frequency sign. In this large momentum regime of the unexpanded action, one of the two weights is negative.
\bibliographystyle{apsrev4-1}
\bibliography{main}
\end{document}